\documentclass[aps,prl,10pt,nofootinbib,twocolumn,superscriptaddress,preprintnumbers,floatfix]{revtex4-2}
\usepackage[nodisplayskipstretch]{setspace}
\usepackage{mathtools}
\usepackage{graphicx}
\usepackage{xcolor}
\usepackage{amssymb}
\usepackage{amsmath}
\usepackage{bm}
\usepackage{etoolbox}
\usepackage[colorlinks=true,linkcolor=blue,citecolor=blue,urlcolor=blue]{hyperref}

\usepackage[english]{babel}
\DeclareMathOperator*{\ext}{ext}
\newcommand{\dd}{\mathrm d}
\newcommand{\Gb}{\bar\Gamma}
\newcommand{\bPhi}{\bm{\Phi}}
\newcommand{\bX}{\bm{X}}
\newcommand{\bs}{\bm{s}}
\newcommand{\Chat}[1]{\hat C_{#1}}
\newcommand{\Wc}{\mathcal W}

\DeclareMathOperator{\artanh}{artanh}

\makeatletter
\patchcmd{\NAT@citexnum}{--\NAT@penalty}{-\NAT@penalty}{}{}
\makeatother

\begin{document}

\title{\sffamily\bfseries Static gravitational potential in scalar-tensor theory to twelfth order in Newton's constant}

\author{Gabriel Luz Almeida}
\affiliation{School of Physics \& Shing-Tung Yau Center, Southeast University, Nanjing 210096, China}
\author{Zhengwen Liu}
\affiliation{School of Physics \& Shing-Tung Yau Center, Southeast University, Nanjing 210096, China}
\author{Xing-Bo Yuan}
\affiliation{Institute of Particle Physics \& Key Laboratory of Quark and Lepton Physics (MOE), Central China Normal University, Wuhan 430079, China}

\begin{abstract}
In massless scalar-tensor gravity, the internal structure of compact bodies affects even their static interaction and leaves its imprint on gravitational waves.
We use a hidden $O(2)$ symmetry to resolve exchanges into chains and compute the 22 coefficients left undetermined by general relativity.
A Legendre transform then yields the exact static two-body potential through twelfth order in Newton's constant for arbitrary field-dependent masses.
Nine of these coefficients vanish, so scalar repulsion balances gravity to this order when the self-consistent charge vectors are orthogonal.
\end{abstract}

\maketitle

\noindent{\bf Introduction.}~The observation of gravitational waves from compact binaries~\cite{LIGOScientific:2016aoc} has turned one of the oldest problems in physics, the two-body problem, into a precision test of gravity~\cite{LIGOScientific:2016lio,LIGOScientific:2018dkp,LIGOScientific:2021sio,LIGOScientific:2025wao}.
To exploit the sensitivity of future observatories such as the Einstein Telescope~\cite{Maggiore:2019uih} and Cosmic Explorer~\cite{Reitze:2019iox}, we need accurate predictions for the motion of these binaries~\cite{Purrer:2019jcp}.
One question is whether gravity is mediated by the metric alone, as in general relativity, or also by a long-range scalar field, as in the scalar-tensor theories of Jordan, Fierz, Brans, and Dicke~\cite{Jordan:1959eg,Fierz:1956zz,Brans:1961sx} and their generalizations~\cite{Bergmann:1968ve,Wagoner:1970vr,Nordtvedt:1970uv}.
The scalar couples to each body's mass, including its gravitational binding energy~\cite{Eardley:1975fgi,Will:1989sk,Damour:1992we,Fujii:2003pa}.
Even the leading interaction therefore depends on the internal structure of the bodies.

\vskip 4pt
Solar-system measurements tightly constrain this coupling in weak fields~\cite{Bertotti:2003rm,Will:2014kxa} but leave room for nonperturbative effects in strong fields.
Neutron stars can acquire large scalar charges through spontaneous scalarization~\cite{Damour:1993hw,Damour:1996ke}, although binary pulsar timing now places stringent bounds on this mechanism~\cite{Freire:2012mg,Zhao:2022vig}.
A companion's field can also induce or amplify a scalar charge~\cite{Barausse:2012da,Palenzuela:2013hsa}.
Since stationary black holes in these theories lack scalar hair~\cite{Chase:1970omy,Hawking:1972qk,Sotiriou:2011dz}, binaries containing a neutron star are natural laboratories for studying this response.

\vskip 4pt
We consider two bodies at rest with a fixed coordinate separation.
Their static potential allows us to study both the nonlinear interactions of the fields and the response of the bodies in the absence of motion and radiation.
In Newtonian gravity the potential consists of a single term.
In general relativity the energy stored in the gravitational field is itself a source of gravity~\cite{Einstein:1938yz,Goldberger:2004jt,Porto:2016pyg,Levi:2018nxp}, giving rise to an infinite series in Newton's constant $G$.
In scalar-tensor theories the scalar field also gravitates and changes the masses of the bodies that produce it~\cite{Eardley:1975fgi,Damour:1992we,Damour:1995kt}.
The static potential supplies the highest power of $G$ at each post-Newtonian order~\cite{Blanchet:2024LRR,Schafer:2018kuf} and contributes to the orbital energy that governs the gravitational-wave phase~\cite{Sennett:2016klh,Bernard:2018ivi,Bernard:2022noq}.
How much of the static potential in scalar-tensor gravity can we infer from general relativity, and what must we calculate anew?

\vskip 4pt
In general relativity the static potential is known to higher orders than the full two-body dynamics.
For moving bodies, calculations extend to fifth post-Newtonian order~\cite{DamourJaranowskiSchafer:2014,BernardEtAl:2016,Marchand:2017pir,FoffaSturani:2019,FoffaPortoRothsteinSturani:2019,Bini:2019nra,Bini:2020wpo,Almeida:2021xwn,Blumlein:2021txe,Porto:2024cwd,PortoRiva:2026} and to $G^5$ for scattering at arbitrary velocities~\cite{BernEtAl:2019PM,KalinLiuPorto:2020,BernEtAl:2022PM,DlapaEtAl:2022PM,DlapaEtAl:2023PM,DamgaardEtAl:2023PM4,JakobsenEtAl:2023PM4,DriesseEtAl:2025PM,DlapaEtAl:2025PM5,BernEtAl:2025G5,DriesseEtAl:2026PM5,BernEtAl:2026complete}.
Multiloop calculations of the static potential reached $G^8$ for arbitrary masses~\cite{Foffa:2016rgu,DamourJaranowski:2017,Foffa:2019hrb,Blumlein:2019zku,Brunello:2025gpf,Brunello:2026anu}.
Two of us then developed the stationary energy method~\cite{LiuYuan:2026}, which gives the total static energy without evaluating individual diagrams.
By stationarity, the energy at degree $N$ in the sources requires the fields only through degree $N/2$.
At $G^{11}$, $74\,092$ ten-loop diagrams thus reduce to 18 spatial integrals.
The method yielded the potential through $G^{12}$ for arbitrary masses and a closed form valid to all orders in $G$ at first order in the mass ratio.
The all-order result now extends to second order in the mass ratio~\cite{LiuZhang:2026,LiuZhang:2026long} and the expansion for arbitrary masses to $G^{36}$~\cite{LiuMaWangZhang:2026}.
Both mass-ratio results were also obtained in~\cite{Monteiro:2026,Monteiro:2026second}.

\vskip 4pt
In scalar-tensor gravity, calculations have reached third post-Newtonian order~\cite{Damour:1992we,Damour:1995kt,Mirshekari:2013vb,Bernard:2018hta,Bernard:2018ivi,Kuntz:2019zef,Almeida:2024uph}, $G^3$ for scattering at arbitrary velocities~\cite{Wilson-Gerow:2025xhr,Bernard:2026old,Almeida:2026abr} and $G^6$ for the static potential~\cite{Almeida:2026stat}.
The higher orders known in general relativity provide only part of the information needed for scalar-tensor gravity.
When distinct exchange patterns carry the same powers of the masses, the potential fixes only their combined contribution.

\vskip 4pt
In this Letter we extend the stationary energy method to distinguish these patterns.
For bodies at rest, a hidden $O(2)$ symmetry mixes the Newtonian potential and the scalar~\cite{Buchdahl:1959}.
The mass and scalar charge of each body form a vector.
A chain of exchanges carries the scalar product of the vectors at its ends and thus retains information about their relative orientation.
By tracking the chains in the field expansion, we resolve the 21 sums known from general relativity into the 43 coefficients needed through $G^{12}$.
A Legendre transform then gives the potential for arbitrary mass functions.
Of the 22 additional coefficients, nine vanish.
They correspond precisely to the patterns in which no chain connects the bodies.
The static force thus vanishes through $G^{12}$ when the charge vectors evaluated in the local fields are orthogonal.

\vskip 6pt
\noindent{\bf Static symmetry.}~We model the bodies as nonspinning point particles in the Einstein frame.
The mass function $M_i(\varphi)$ describes the response of body~$i$ to the scalar~\cite{Eardley:1975fgi}.
We set $c=1$, denote the gravitational constant in the action by $G$ and use the scalar normalization of Damour and Esposito-Far\`ese~\cite{Damour:1992we}.
Writing $\varphi=\varphi_0+\phi$, we expand about the asymptotic value $\varphi_0$,
\begin{equation}\label{eq:mass}
M_i(\varphi)=m_i\Big[1+\sum_{k\ge1}\frac{a_{ik}}{k!}\,\phi^k\Big],\qquad m_i=M_i(\varphi_0).
\end{equation}
The sensitivities $a_{ik}$ encode the internal structure of body~$i$.
The first, $a_{i1}$, is the scalar charge per unit mass of the isolated body.
The higher sensitivities describe how the charge varies with the field.
All sensitivities vanish for black holes~\cite{Will:1989sk,Mirshekari:2013vb}.
The first two derivatives of $\ln M_i$ at $\varphi_0$ give the usual parameters $\alpha_i=a_{i1}$ and $\beta_i=a_{i2}-a_{i1}^2$~\cite{Damour:1992we}.

\vskip 4pt
To exhibit the symmetry, we write the static metric as $\dd s^2=e^{2\Phi}\dd t^2-e^{-2\Phi}\dd\ell^2$, where $\dd\ell^2$ is the line element of the spatial metric $\gamma$~\cite{KolSmolkin:2008,Kol:2010si}.
Far from the bodies, $\Phi$ reduces to the Newtonian potential, a name we retain throughout.
In standard harmonic gauge the static energy is
\begin{equation}\label{eq:E}
\begin{aligned}
E={}&\frac{1}{8\pi G}\int\dd^3x\,\sqrt\gamma\,\big(|\nabla\Phi|^2+|\nabla\phi|^2\big)+E_\gamma\\
&+\sum_ie^{\Phi(x_i)}M_i\big(\varphi(x_i)\big),
\end{aligned}
\end{equation}
where $\gamma$ defines the norms and $x_i$ denotes the position of body~$i$.
The term $E_\gamma$ depends only on $\gamma$ and includes the harmonic gauge-fixing term~\cite{Kol:2010si}.
At fixed coordinate separation $r=|x_1-x_2|$, the stationary value of $E$ gives the static potential $V$ after subtraction of the rest energies $m_1+m_2$.
The equal coefficients of the two gradient terms make the field energy in the first line invariant under $O(2)$ rotations of the doublet $\bPhi=(\Phi,\phi)$.
These rotations, the static Buchdahl transformations~\cite{Buchdahl:1959,Barrientos:2024uuq}, are among the hidden symmetries of gravity that emerge for time-independent fields~\cite{Ehlers:1959aug,Geroch:1970nt,Stephani:2003tm}.

\vskip 4pt
The symmetry is broken only by the couplings $f_i(\bPhi)=e^\Phi M_i(\varphi)/m_i$ of the bodies.
At leading order, body~$i$ sources the doublet with the charge vector $m_i(1,a_{i1})$.
We can rotate either vector onto the Newtonian axis.
A single rotation can bring both onto this axis only if $a_{11}=a_{21}$.
The relative angle thus carries information absent from general relativity.

\vskip 6pt
\noindent{\bf Chains and Legendre transformation.}~To separate the nonlinear interactions of the fields from the response of the bodies, we first replace each body by a fixed two-component source $\bs_i$ coupled linearly to the doublet.
The Newtonian and scalar components of each source can now vary independently.
Let~$W(\bs_1,\bs_2;r)$ be the stationary value of the field energy plus $\sum_i\bs_i{\cdot}\bPhi(x_i)$.

\begin{figure}[!t]
\centering
\includegraphics{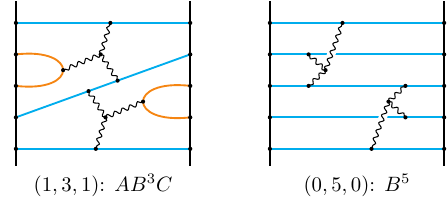}
\caption{Two eight-loop diagrams contributing to the same correlator $\Gb_{55}$ of general relativity in~\eqref{eq:sumrule}.
Their weights $AB^3C$ (left) and $B^5$ (right) coincide for parallel sources.
Cyan chains connect the two bodies (vertical lines).
Orange chains return to the same body but contribute to the interaction because the spatial metric (wavy lines) links them to the cyan chains.
Dots mark source insertions and vertices. A crossing without a dot is not a vertex.}
\label{fig:chains}
\end{figure}

\vskip 4pt
The expansion of $W$ in the sources generates static diagrams with lines for the doublet and the spatial metric.
Since the field energy is quadratic in the doublet, each bulk vertex carries either two doublet lines or none.
The doublet lines thus form chains linked by the spatial metric (Figure~\ref{fig:chains}).
By $O(2)$ symmetry, each chain contributes the scalar product of the sources at its ends.
With $\bX_i=G\bs_i/r$ we obtain
\begin{gather}
A=\bX_1\cdot\bX_1,\qquad B=\bX_1\cdot\bX_2,\qquad C=\bX_2\cdot\bX_2,\nonumber\\
W=-\frac rG\sum_{n_{11},n_{12},n_{22}\ge0}\Chat{n_{11}n_{12}n_{22}}\,A^{n_{11}}B^{n_{12}}C^{n_{22}}.\label{eq:Wchain}
\end{gather}
Each chain-resolved correlator $\Chat{n_{11}n_{12}n_{22}}$ sums all diagrams with the same chain pattern.
There are $n_{11}$ chains from body~1 to itself, $n_{12}$ between the bodies and $n_{22}$ from body~2 to itself.
This gives $n_1=2n_{11}+n_{12}$ source insertions on body~1 and $n_2=2n_{22}+n_{12}$ on body~2.
Diagrams with all insertions on one body are self-energies and vanish in dimensional regularization.

\vskip 4pt
The correlators are universal because the mass functions do not enter $W$.
They also apply to several massless scalars with a flat field space.
The sources then have more components, but the same three scalar products suffice (Supplemental Material).

\vskip 4pt
Why does general relativity determine only sums of these correlators?
For pure mass sources, $\bX_i=(\mu_i,0)$, every weight $A^{n_{11}}B^{n_{12}}C^{n_{22}}$ reduces to $\mu_1^{n_1}\mu_2^{n_2}$.
At fixed $(n_1,n_2)$, these powers carry no information about how the insertions are paired.
In this limit $W$ generates the correlators $\Gb_{n_1n_2}$ of general relativity~\cite{Brunello:2026anu,LiuYuan:2026}.
Matching powers of $\mu_1$ and $\mu_2$ gives the sum rule
\begin{equation}\label{eq:sumrule}
\sum_{n_{12}}\Chat{n_{11}n_{12}n_{22}}=\frac{\Gb_{n_1n_2}}{n_1!\,n_2!}\qquad(n_1,n_2\ \text{fixed}).
\end{equation}
The weights $AB^3C$ and $B^5$ in Figure~\ref{fig:chains} differ by $B^3(AC-B^2)$.
For pure mass sources both reduce to $B^5$, as does the third weight $A^2BC^2$ in the $(5,5)$ row.

\vskip 4pt
At leading order $\bX_i=u_i(1,a_{i1})$ with $u_i=Gm_i/r$, so $A=u_1^2(1+a_{11}^2)$, $B=u_1u_2(1+a_{11}a_{21})$ and $C=u_2^2(1+a_{21}^2)$.
The Gram determinant is
\begin{equation}\label{eq:Gram}
AC-B^2=u_1^2u_2^2(a_{11}-a_{21})^2 .
\end{equation}
For parallel sources this determinant vanishes.
A calculation restricted to such sources cannot distinguish the individual terms in~\eqref{eq:sumrule}.

\vskip 4pt
Once we know $W$, we can restore the nonlinear couplings of the bodies without further integration.
The Legendre transform generalizes a closed formula for general relativity~\cite{Brunello:2026anu}.
We treat the local field values $\bPhi_i=(\Phi_i,\phi_i)$ as independent variables and use $\bs_i$ as Lagrange multipliers to impose $\bPhi_i=\bPhi(x_i)$.
Eliminating the doublet and the spatial metric at fixed sources gives
\begin{equation}\label{eq:legendre}
\begin{split}
V=\ext_{\bs_i,\bPhi_i}\Big\{&W-\sum_i\bs_i\cdot\bPhi_i\\
&+\sum_im_i[f_i(\bPhi_i)-1]\Big\},
\end{split}
\end{equation}
where $\ext$ denotes the stationary value, attained at
\begin{equation}\label{eq:stationarity}
\bPhi_i=\frac{\partial W}{\partial\bs_i},\qquad \bs_i=m_i\,\frac{\partial f_i(\bPhi_i)}{\partial\bPhi_i}.
\end{equation}
The first equation gives the field at each body in terms of the sources.
The second determines the charge vector $\bs_i=e^{\Phi_i}(M_i,\dd M_i/\dd\varphi)$ in that field, with $M_i$ and its derivative evaluated at $\varphi_0+\phi_i$.
The sources and local fields must therefore be found self-consistently, as in models of dynamical scalarization~\cite{Palenzuela:2013hsa,Sennett:2017lcx}.
At leading order $W=-G\bs_1\cdot\bs_2/r$.
We iterate~\eqref{eq:stationarity} to obtain
\begin{equation}\label{eq:V2}
\begin{split}
V={}&-\frac{Gm_1m_2}{r}\,(1+a_{11}a_{21})+\frac{G^2m_1m_2}{2r^2}\\
&\times\big[m_1(1+2a_{11}a_{21}+a_{11}^2a_{22})+(1{\leftrightarrow}2)\big]+\dots.
\end{split}
\end{equation}
At leading order, scalar exchange attracts like charges and repels opposite ones.
At $G^2$, $a_{11}^2a_{22}$ measures how body~2 responds to the scalar field of body~1.

\vskip 4pt
Each chain has two ends, so the number $N=n_1+n_2$ of source insertions is even.
A nonzero correlator with $N$ insertions represents diagrams with $N-2$ loops and first enters $V$ at order $G^{N-1}$.
The Legendre transform supplies the next order, $G^N$, without new correlators~\cite{Foffa:2019hrb,Almeida:2026stat}.
Twelve insertions therefore suffice through $G^{12}$.

\vskip 6pt
\noindent{\bf Correlators.}~For $n_1\le n_2$, a row of Table~\ref{tab:C} has one entry for each $n_{11}=0,\ldots,\lfloor n_1/2\rfloor$.
Up to body exchange, this gives 43 coefficients in 21 rows through $N=12$.
General relativity fixes each row sum~\cite{LiuYuan:2026}.

\vskip 4pt
Given the row sums, it suffices to determine the 22 coefficients with $n_{11}\ge1$.
The nine with $n_{12}=0$ vanish.
The other thirteen are nonzero and involve all three types of chain.
One first contributes at $G^5$, two at $G^7$, four at $G^9$ and six at $G^{11}$.

\begin{table}[!t]
\caption{\label{tab:C}Chain-resolved correlators $\Chat{n_{11}n_{12}n_{22}}$ through $N=12$ for $n_1\le n_2$.
The row and column fix $n_{12}=n_1-2n_{11}$ and $n_{22}=n_{11}+(n_2-n_1)/2$.
Exchanging the bodies interchanges $n_{11}$ and $n_{22}$.
Each row sums to $\Gb_{n_1n_2}/(n_1!\,n_2!)$.
Blank cells denote inadmissible patterns.
Bold entries are nonzero coefficients with $n_{11}\ge1$.}
\footnotesize
\begin{ruledtabular}
\begin{tabular}{cclccc}
$N$ & $(n_1,n_2)$ & $n_{11}=0$ & $1$ & $2$ & $3$\\
\hline
2 & $(1,1)$ & $1$ &  &  & \\
\noalign{\vskip 2.5pt}4 & $(1,3)$ & $1/3$ &  &  & \\
 & $(2,2)$ & $2$ & $0$ &  & \\
\noalign{\vskip 2.5pt}6 & $(1,5)$ & $1/5$ &  &  & \\
 & $(2,4)$ & $10/3$ & $0$ &  & \\
 & $(3,3)$ & $40/3$ & $\mathbf{2/3}$ &  & \\
\noalign{\vskip 2.5pt}8 & $(1,7)$ & $1/7$ &  &  & \\
 & $(2,6)$ & $40/9$ & $0$ &  & \\
 & $(3,5)$ & $388/9$ & $\mathbf{1}$ &  & \\
 & $(4,4)$ & $392/3$ & $\mathbf{128/9}$ & $0$ & \\
\noalign{\vskip 2.5pt}10 & $(1,9)$ & $1/9$ &  &  & \\
 & $(2,8)$ & $244/45$ & $0$ &  & \\
 & $(3,7)$ & $1376/15$ & $\mathbf{4/3}$ &  & \\
 & $(4,6)$ & $5744/9$ & $\mathbf{1604/45}$ & $0$ & \\
 & $(5,5)$ & $7776/5$ & $\mathbf{832/3}$ & $\mathbf{14/5}$ & \\
\noalign{\vskip 2.5pt}12 & $(1,11)$ & $1/11$ &  &  & \\
 & $(2,10)$ & $662/105$ & $0$ &  & \\
 & $(3,9)$ & $2281352/14175$ & $\mathbf{5/3}$ &  & \\
 & $(4,8)$ & $3816752/2025$ & $\mathbf{141968/2025}$ & $0$ & \\
 & $(5,7)$ & $4143776/405$ & $\mathbf{394648/405}$ & $\mathbf{6}$ & \\
 & $(6,6)$ & $937024/45$ & $\mathbf{48736/9}$ & $\mathbf{19436/135}$ & $0$
\end{tabular}
\end{ruledtabular}
\end{table}

\vskip 4pt
Because of the nine zeros, every term in $W$ through twelve insertions contains a factor of $B$.
At the stationary point in~\eqref{eq:legendre}, $\dd V/\dd r=\partial W/\partial r$ with the sources held fixed in the partial derivative.
Thus the static force vanishes through $G^{12}$ if the self-consistent sources are orthogonal.
Terms linear in $B$ survive differentiation with respect to the sources, so neither the local fields nor $V$ need vanish at that separation.

\vskip 4pt
The zeros do not follow from $O(2)$ symmetry alone.
The field energy can retain this symmetry in $d$ spatial dimensions, yet $\Chat{101}$ is proportional to $d-3$ near $d=3$ (Supplemental Material).

\vskip 4pt
For a single chain between the bodies ($n_{12}=1$) we find the coefficient $(N-2)!/(n_1!\,n_2!)$ through $N=12$.
This formula covers six of the thirteen entries in bold.
In the $(n,n)$ rows the entries with $n_{11}>0$ contribute $5\%$ of the row sum at $n=3$ and $21\%$ at $n=6$.
The rest comes from $\Chat{0n0}=4^{n-1}(2n-1)^{n-2}/n!$ through $n=6$, with every chain connecting the bodies.

\vskip 4pt
To separate the entries of a row, we project onto monomials in the source components.
Consider the $(4,8)$ row at ten loops.
Writing $\bX_i=(\mu_i,\sigma_i)$ and setting $\sigma_2=0$, we find that this row contributes
\begin{equation}\label{eq:example}
\begin{split}
\mu_2^8\big[&\Chat{204}\,\sigma_1^4+(2\Chat{204}+\Chat{123})\,\mu_1^2\sigma_1^2\\
&+(\Chat{204}+\Chat{123}+\Chat{042})\,\mu_1^4\big]
\end{split}
\end{equation}
to $-GW/r$.
Inside the brackets, the coefficient of $\sigma_1^4$ isolates $\Chat{204}$, for which no chain connects the bodies.
The mixed term then determines $\Chat{123}$, while the coefficient of $\mu_1^4$ gives the known row sum.

\vskip 4pt
We extend the stationary energy method~\cite{LiuYuan:2026} by labeling terms in the field expansion with their powers of $A$, $B$ and $C$.
At each degree the Poisson equations are linear in the unknown fields.
Each label selects products of lower-order fields already present in general relativity, so no new type of integral is needed.
By stationarity, fields through degree six suffice at ten loops.
We evaluate the integrals analytically in dimensional regularization.
Poles at $d=3$ and transcendental constants cancel within each chain pattern, leaving rational coefficients.

\vskip 4pt
At ten and twelve insertions, we include projections with $\sigma_2\ne0$ to determine every row with multiple entries independently of its sum.
Recovering the known sums checks the calculation, but a mislabeled term could escape this test.
We therefore solve the field equations again for selected sources without chain labels.
Together with the sums, these projections fix the same entries.

\vskip 4pt
As a separate check, we change the spatial metric variable and integration methods while keeping the gauge and regularization fixed.
We recover the exact values through eight insertions and find numerical agreement at ten and twelve, using the known sums for $(4,6)$ and $(5,5)$ (Supplemental Material).

\vskip 6pt
\noindent{\bf Static potential.}~We substitute the correlators in Table~\ref{tab:C} into~\eqref{eq:Wchain} and iterate~\eqref{eq:stationarity}.
For arbitrary mass functions the result in standard harmonic gauge is
\begin{equation}\label{eq:Vform}
V=\sum_{n=1}^{12}\frac{G^n}{r^n}\sum_{p+q=n+1}m_1^pm_2^q\,v_{pq}(a_{ik})+O(G^{13}).
\end{equation}
We give $V$ before eliminating accelerations from the full Lagrangian, since this step changes the static terms.
For $p,q\ge1$, $v_{pq}$ is a polynomial with rational coefficients.
It involves only $a_{1k}$ for $k\le q$ and $a_{2k}$ for $k\le p$.
Exchanging the bodies maps $v_{pq}$ to $v_{qp}$.
Of the $28\,460$ terms in the ancillary file, the row sums leave $16\,589$ undetermined.
The nine zeros fix $8143$ of these. The remaining $8446$ depend on the other thirteen coefficients.

\vskip 4pt
The $(5,5)$ row illustrates how the new coefficients enter the potential.
At $G^9$ its three patterns, two of which appear in Figure~\ref{fig:chains}, contribute
\begin{equation*}
\begin{split}
&\frac{5506}{3}(1+a_{11}a_{21})^5+\frac{4244}{15}(1+a_{11}a_{21})^3(a_{11}-a_{21})^2\\
&+\frac{14}{5}(1+a_{11}a_{21})(a_{11}-a_{21})^4
\end{split}
\end{equation*}
to the coefficient of $-G^9m_1^5m_2^5/r^9$.
The first prefactor is the known row sum.
The other two are $\Chat{131}+2\Chat{212}$ and $\Chat{212}$, respectively.
The terms they multiply vanish for $a_{11}=a_{21}$, as expected from~\eqref{eq:Gram}.

\vskip 4pt
The local scalar field can rotate each charge vector.
For exponential couplings $M_i=m_i e^{a_{i1}\phi}$, the directions are fixed and the potential reduces to 882 terms in the three scalar products $1+a_{i1}a_{j1}$ (Supplemental Material).
If $a_{11}a_{21}=-1$, the vectors remain orthogonal at every separation.
With $V(\infty)=0$, the potential itself then vanishes through $G^{12}$, in analogy with the equilibrium of extremally charged bodies~\cite{Majumdar:1947eu,Papaetrou:1947ib}.

\vskip 4pt
All 412 terms through $G^6$ agree with a calculation based on Feynman integrals~\cite{Almeida:2026stat} that uses no chain labels.
This tests the Legendre transform and the values $\Chat{101}=\Chat{102}=0$ and $\Chat{111}=2/3$.
We also expand the exact energy of a test body with arbitrary sensitivities in the field of a scalar-charged companion~\cite{Fisher:1948yn,Janis:1968zz}.
After subtracting the rest energy, we recover every term linear in the test mass through $G^{12}$.

\vskip 6pt
\noindent{\bf Conclusions.}~Through $G^{12}$, just 22 universal coefficients suffice to extend the static potential of general relativity to massless scalar-tensor gravity.
They apply to any number of massless scalars with a flat field space~\cite{Damour:1992we}.
The internal structure of each body enters only through its mass function in the Legendre transform.
The nine zeros ensure that scalar repulsion balances gravity through $G^{12}$ whenever the charge vectors evaluated in the local fields are orthogonal.
Exponential couplings fix the directions of these vectors, so a balance at leading order persists at every separation.
Whether this cancellation extends to all orders remains open.

\vskip 4pt
To relate the binding energy of a circular orbit to its frequency, we also need the velocity-dependent terms.
Motion, however, breaks the symmetry between the Newtonian potential and the scalar.
Which of these terms can we still infer from general relativity?
The resulting conservative dynamics could be incorporated into effective-one-body models~\cite{Buonanno:1998gg,Julie:2017pkb,Julie:2017ucp,Julie:2022qux,Jain:2022nxs,Jain:2023fvt} and tested against scattering calculations~\cite{Jain:2023vlf,Wilson-Gerow:2025xhr,Bernard:2026old,Almeida:2026abr}.
Combining these dynamics with results on radiation~\cite{Lang:2013fna,Lang:2014osa,Sennett:2016klh,Bernard:2022noq,Almeida:2026rad} and finite-size effects~\cite{Bernard:2019yfz,Bernard:2019yfzE,BernardDonesMougiakakos:2024,Creci:2024wfu,Liu:2026tidal} would improve waveform models beyond general relativity.

\vskip 6pt
\begin{samepage}
\noindent{\bf Acknowledgments.} This work was supported by the Start-up Research Fund of Southeast University (No.\,RF1028624160).
This work is supported by the National Natural Science Foundation of China under Grant Nos.\,12575099, 12635005 and 12135006, and by the Fundamental Research Funds for the Central Universities under Grant Nos.\,CCNU26IA32 and 30101260382.
Large language models were used under the authors' direction to assist with writing verification scripts and editing the manuscript.
The authors reviewed and verified the results and take full responsibility for them and for the final text.
\par\end{samepage}

\makeatletter
\auto@bib@empty
\begingroup
\let\auto@bib@innerbib\@empty

\providecommand{\href}[2]{#2}\begingroup\raggedright\endgroup

\endgroup
\makeatother

\clearpage
\onecolumngrid
\setcounter{equation}{0}
\setcounter{table}{0}
\renewcommand{\theequation}{S\arabic{equation}}
\renewcommand{\theHequation}{S\arabic{equation}}
\renewcommand{\thetable}{S\arabic{table}}
\renewcommand{\theHtable}{S\arabic{table}}
\setlength{\belowdisplayskip}{6pt plus 2pt minus 2pt}

\begin{center}
{\large\bfseries Supplemental Material}
\end{center}
\vskip 4pt

\noindent We extend the stationary energy method developed for general relativity~\cite{LiuYuan:2026} to massless scalar-tensor gravity.
By $O(2)$ symmetry, each chain joining two insertions carries the scalar product of the sources at its ends.
We retain these factors as we solve the field equations for linear sources (Sections~1 and~2).
Since the energy is stationary with respect to the fields, their expansion through degree six in the sources suffices to determine $W$ through twelve insertions (Section~3).
Expanding $\Wc=-GW/r$ in the source components gives linear equations for the individual correlators in Table~\ref{tab:C} (Section~4).
A Legendre transform then restores the nonlinear couplings and gives the potential through $G^{12}$ without further integration (Section~5).

\vskip 4pt
We use the notation of the Letter.
Each row of Table~\ref{tab:C} corresponds to a pair of insertion counts $(n_1,n_2)$, and each entry to a chain topology $(n_{11},n_{12},n_{22})$.
For the analytic results in the table we use the spatial metric variable $\gamma_{jk}-\delta_{jk}$.
In Sections~2, 3 and~6 we give the more compact expressions in terms of $h^{jk}=\delta^{jk}-\sqrt\gamma\,\gamma^{jk}$, the variable used to check individual chain patterns in Section~8.
The doublet couples linearly to $h$, which simplifies both the field equations and the energy integrals.

\vskip 8pt
\noindent{\bf 1.~Static energy.}~In three spatial dimensions the Newtonian potential and the scalar enter the field energy symmetrically.
To see how to preserve this symmetry in dimensional regularization, we start from the action in $d+1$ dimensions,
\begin{equation}\label{eq:Saction}
S=-\frac{1}{16\pi G}\int\dd^{d+1}x\,\sqrt{|g|}\,\big(R-2g^{\mu\nu}\,\partial_\mu\varphi\,\partial_\nu\varphi\big)-\sum_i\int M_i(\varphi)\,\dd\tau_i,
\end{equation}
where the metric has signature $(+,-,\dots,-)$.
We parametrize the static metric~\cite{KolSmolkin:2008,Kol:2010si} as $\dd s^2=e^{2\Phi}\dd t^2-e^{-2\Phi/(d-2)}\dd\ell^2$ and include the harmonic gauge-fixing term~\cite{Kol:2010si}.
The static energy is minus the Lagrangian,
\begin{equation}\label{eq:SE}
E=\frac{1}{16\pi G}\int\dd^dx\,\sqrt\gamma\,\Big[\frac{d-1}{d-2}\,|\nabla\Phi|^2+2\,|\nabla\phi|^2-R[\gamma]+\frac12\,|\Delta_\gamma\bm x|^2\Big]+\sum_ie^{\Phi(x_i)}M_i\big(\varphi(x_i)\big),
\end{equation}
where $\Delta_\gamma$ is the Laplacian of the spatial metric.
Holding the bodies at rest violates the harmonic coordinate condition $\Delta_\gamma\bm x=0$ at order $G^2$ by an amount proportional to $\dd V/\dd r$.
The gauge-fixing term is quadratic in this violation and carries a factor of $1/G$, so it first contributes at $G^3$.
At $d=3$ the two kinetic terms have equal coefficients, and~\eqref{eq:SE} reduces to~\eqref{eq:E} with $E_\gamma=(16\pi G)^{-1}\int\dd^3x\,\sqrt\gamma\,\big(-R[\gamma]+\tfrac12|\Delta_\gamma\bm x|^2\big)$.

\vskip 4pt
Away from $d=3$ we are free to choose the normalization of the scalar.
Replacing the coefficient 2 of its kinetic term in~\eqref{eq:SE} by $(d-1)/(d-2)$ preserves the rotation symmetry and hence the chain expansion~\eqref{eq:Wchain}.
This change amounts to rescaling $\phi$ and multiplying each $a_{ik}$ by $[(d-1)/(2d-4)]^{k/2}=1+O(d-3)$.
Since the poles at $d=3$ cancel within each topology (Section~3), the two normalizations give the same potential.

\vskip 8pt
\noindent{\bf 2.~Fields and chains.}~For linear sources we construct the static fields by solving a sequence of Poisson equations.
In terms of $h^{jk}=\delta^{jk}-\sqrt\gamma\,\gamma^{jk}$, the field energy on the first line of equation~\eqref{eq:E} takes the form
\begin{equation}\label{eq:Sfield}
\mathcal E[\bPhi,h]=\frac{1}{16\pi G}\int\dd^3x\,\Big[2\big(\delta^{jk}-h^{jk}\big)\,\partial_j\bPhi\cdot\partial_k\bPhi+L_2(h)+L_3(h)+\dots\Big],
\end{equation}
where $L_n$ denotes the term of degree $n$ in the expansion of $\sqrt\gamma\,\gamma^{jk}\big(\Gamma^l_{jk}\Gamma^m_{lm}-\Gamma^l_{jm}\Gamma^m_{kl}\big)+\tfrac12\sqrt\gamma\,|\Delta_\gamma\bm x|^2$ in powers of $h$.
Here $\Gamma^l_{jk}$ are the Christoffel symbols of $\gamma$.
Up to total derivatives, the terms containing Christoffel symbols equal $-\sqrt\gamma\,R[\gamma]$ and $L_2=\tfrac14\big(\partial_lh^{jk}\,\partial_lh^{jk}-\partial_lh^{jj}\,\partial_lh^{kk}\big)$.
In $d$ spatial dimensions the factor 2 in~\eqref{eq:Sfield} becomes $(d-1)/(d-2)$, and the second term in $L_2$ acquires a factor of $1/(d-2)$.
The interaction is quadratic in $\bPhi$ and linear in $h$, so each bulk vertex involving the doublet joins two doublet lines to one metric line.

\vskip 4pt
The stationary value of $\mathcal E+\sum_i\bs_i\cdot\bPhi(x_i)$ is $W$.
We expand the fields in powers of the sources, $\bPhi=\bPhi_{(1)}+\bPhi_{(3)}+\bPhi_{(5)}+\dots$ and $h=h_{(2)}+h_{(4)}+h_{(6)}+\dots$, where the subscript in parentheses denotes the degree.
Each successive Poisson equation involves only lower-degree fields on its right-hand side.
The first three are
\begin{equation}\label{eq:Sfields}
\Delta\bPhi_{(1)}=4\pi G\sum_i\bs_i\,\delta(x-x_i),\quad\Delta h_{(2)}^{jk}=2\,\delta^{jk}\,\partial_l\bPhi_{(1)}\cdot\partial_l\bPhi_{(1)}-4\,\partial_j\bPhi_{(1)}\cdot\partial_k\bPhi_{(1)},\quad\Delta\bPhi_{(3)}=\partial_j\big(h_{(2)}^{jk}\,\partial_k\bPhi_{(1)}\big).
\end{equation}

\vskip 4pt
Each chain in a term of $h$ joins two source insertions and contributes a factor $A$, $B$ or $C$ to the label of that term.
A term of $\bPhi$ also has one open chain, which runs from an insertion to the field point and carries the corresponding source vector.
In units $G=r=1$ the first three fields are
\begin{equation}\label{eq:Slabels}
\begin{gathered}
\bPhi_{(1)}=-\frac{\bX_1}{r_1}-\frac{\bX_2}{r_2},\qquad h_{(2)}=A\,H_{11}+2B\,H_{12}+C\,H_{22},\\
\bPhi_{(3)}=\bX_1\big(A\,\psi_{1,11}+2B\,\psi_{1,12}+C\,\psi_{1,22}\big)+\bX_2\big(A\,\psi_{2,11}+2B\,\psi_{2,12}+C\,\psi_{2,22}\big),
\end{gathered}
\end{equation}
where $r_i$ is the distance from body~$i$.
The first index of $\psi$ identifies the source of the open chain and the other two identify the endpoints of the remaining chain.
For example, the terms in $\bPhi_{(5)}$ with two insertions on body~1 and three on body~2 carry one of three labels, $\bX_1BC$, $\bX_2AC$ or $\bX_2B^2$.
The three tensors in $h_{(2)}$ take the form~\cite{Fock:1959}
\begin{equation}\label{eq:SH}
H_{11}^{jk}=\frac{\partial_jr_1\,\partial_kr_1}{r_1^2},\qquad H_{22}^{jk}=\frac{\partial_jr_2\,\partial_kr_2}{r_2^2},\qquad
H_{12}^{jk}=-2\Big(\frac{\partial^2}{\partial x_1^j\,\partial x_2^k}+\frac{\partial^2}{\partial x_1^k\,\partial x_2^j}-\delta^{jk}\,\frac{\partial^2}{\partial x_1^l\,\partial x_2^l}\Big)\ln(r_1+r_2+r),
\end{equation}
where the derivatives in $H_{12}^{jk}$ also act on $r=|x_1-x_2|$ before we set $r=1$.
Matching the labels in~\eqref{eq:Sfields} gives, for example, $\Delta\psi_{1,12}=-\partial_j\big(H_{12}^{jk}\,\partial_kr_1^{-1}\big)$.
The three solutions with an open chain from body~1 are
\begin{equation}\label{eq:Spsi}
\psi_{1,11}=-\frac1{3\,r_1^3},\qquad \psi_{1,12}=\frac{(1+r_1-r_2)(r_1+r_2^2-r_1^2-1)}{r_1^3},\qquad \psi_{1,22}=\frac{(1+r_1^2-r_2^2)^2-4\,r_1^2}{8\,r_1^3r_2^2},
\end{equation}
and exchanging the bodies gives the other three.

\vskip 4pt
At each degree, the Poisson equations separate by label.
Their right-hand sides contain products of lower-order fields whose labels combine to give the required powers of $A$, $B$ and $C$.
The same products occur in general relativity.
For pure mass sources the labeled solutions sum to the known fields~\cite{LiuYuan:2026}.

\vskip 8pt
\noindent{\bf 3.~Energy with $N$ insertions.}~Let $W_N$ denote the part of $W$ with $N$ source insertions.
Truncating the fields at degree $N/2$ leaves an error of degree $N/2+1$ or higher.
By stationarity, this error enters the energy quadratically, starting at degree $N+2$~\cite{LiuYuan:2026}.
To compute $W_N$, we substitute the truncated fields into the energy, integrate by parts and apply the field equations.
For example, under the integral for $W_4$, the equation for $h_{(2)}$ replaces $-2h_{(2)}^{jk}\,\partial_j\bPhi_{(1)}\cdot\partial_k\bPhi_{(1)}$ by $-2L_2(h_{(2)})$.
Adding the quadratic metric term in~\eqref{eq:Sfield} leaves $-L_2(h_{(2)})$.
At $d=3$ and in units $G=r=1$ we obtain $W_2=-B$ and
{\allowdisplaybreaks
\begin{align}
W_4&=-\frac1{16\pi}\int\!\dd^3x\,L_2(h_{(2)}),\label{eq:SW4}\\
W_6&=\frac1{16\pi}\int\!\dd^3x\,\Big[-2h_{(2)}^{jk}\,\partial_j\bPhi_{(1)}\cdot\partial_k\bPhi_{(3)}+L_3(h_{(2)})\Big],\label{eq:SW6}\\
W_8&=\frac1{16\pi}\int\!\dd^3x\,\Big[-2h_{(2)}^{jk}\,\partial_j\bPhi_{(3)}\cdot\partial_k\bPhi_{(3)}+L_4(h_{(2)})-L_2(h_{(4)})\Big],\label{eq:SW8}\\
W_{10}&=\frac1{16\pi}\int\!\dd^3x\,\Big[-2\,\partial_j\bPhi_{(5)}\cdot\partial_j\bPhi_{(5)}-2h_{(4)}^{jk}\,\partial_j\bPhi_{(3)}\cdot\partial_k\bPhi_{(3)}+L_5(h_{(2)})\nonumber\\*
&\hspace{5.4em}+4L_4(h_{(2)},h_{(2)},h_{(2)},h_{(4)})+3L_3(h_{(2)},h_{(4)},h_{(4)})\Big],\label{eq:SW10}\\
W_{12}&=\frac1{16\pi}\int\!\dd^3x\,\Big[-2h_{(2)}^{jk}\,\partial_j\bPhi_{(5)}\cdot\partial_k\bPhi_{(5)}-4h_{(4)}^{jk}\,\partial_j\bPhi_{(3)}\cdot\partial_k\bPhi_{(5)}-L_2(h_{(6)})+L_6(h_{(2)})\nonumber\\*
&\hspace{5.4em}+5L_5(h_{(2)},h_{(2)},h_{(2)},h_{(2)},h_{(4)})+6L_4(h_{(2)},h_{(2)},h_{(4)},h_{(4)})+L_3(h_{(4)})\Big],\label{eq:SW12}
\end{align}}%
where $L_n$ with several arguments denotes the symmetric multilinear form satisfying $L_n(h,\dots,h)=L_n(h)$.
In $d$ dimensions the terms containing doublet fields carry an additional factor of $(d-1)/(2d-4)$.
Taking the scalar product of two doublet fields joins their open chains into one and supplies a further factor $A$, $B$ or $C$.
The coefficient of $A^{n_{11}}B^{n_{12}}C^{n_{22}}$ in each integrand thus contributes to $-\Chat{n_{11}n_{12}n_{22}}$, since $\Wc=-W$ in these units.
Equations~\eqref{eq:SW4}-\eqref{eq:SW12} include all diagrams at the indicated orders, with $15\,786$ at $N=12$ alone (Table~\ref{tab:Sorders}).

\vskip 4pt
These expressions are the starting point for the separate evaluation of chain patterns in Section~8.
For Table~\ref{tab:C} we use $\gamma_{jk}-\delta_{jk}$ and the corresponding integral representations developed for general relativity~\cite{LiuYuan:2026}.
The change of variable and integrations by parts alter the integrands but leave each $W_N$ unchanged.

\vskip 4pt
For rows with at most three insertions on one body and for the $(4,8)$ row, we expand the energy about the exact field of a single body.
For instance, the field of body~2 in isolation depends on its source only through $\bX_2$ and $C$, so its expansion retains the chain labels.

\begin{table}[!ht]
\caption{\label{tab:Sorders}Fields, diagrams and correlators at each order.
Column five lists the highest-degree field needed for $N$ insertions.
Using $h$ as in~\eqref{eq:Sfield}, we count diagrams with insertions on both bodies up to body exchange.
With $\gamma_{jk}-\delta_{jk}$ the count at $N=12$ is $74\,092$~\cite{LiuYuan:2026}.
The last two columns show how many coefficients the row sums leave undetermined and how many of these are nonzero.}
\footnotesize
\begin{ruledtabular}
\begin{tabular}{cccrclcc}
$N$ & order & loops & diagrams & highest field & rows $(n_1,n_2)$ & open & nonzero\\
\hline
2 & $G$ & 0 & $1$ & $\bPhi_{(1)}$ & $(1,1)$ & 0 & 0\\
4 & $G^{3}$ & 2 & $3$ & $h_{(2)}$ & $(1,3)$, $(2,2)$ & 1 & 0\\
6 & $G^{5}$ & 4 & $16$ & $\bPhi_{(3)}$ & $(1,5)$, $(2,4)$, $(3,3)$ & 2 & 1\\
8 & $G^{7}$ & 6 & $128$ & $h_{(4)}$ & $(1,7)$, $(2,6)$, $(3,5)$, $(4,4)$ & 4 & 2\\
10 & $G^{9}$ & 8 & $1300$ & $\bPhi_{(5)}$ & $(1,9)$, $(2,8)$, $(3,7)$, $(4,6)$, $(5,5)$ & 6 & 4\\
12 & $G^{11}$ & 10 & $15\,786$ & $h_{(6)}$ & $(1,11)$, $(2,10)$, $(3,9)$, $(4,8)$, $(5,7)$, $(6,6)$ & 9 & 6%
\end{tabular}
\end{ruledtabular}
\end{table}

\vskip 4pt
{\it Regularization.}~The integrals converge at infinity, but the energy density is singular at the bodies.
In dimensional regularization~\cite{tHooftVeltman:1972} we write each integral as its Hadamard finite part~\cite{Hadamard:1923} at $d=3$ plus a local correction at each body.
We derive these corrections from the $d$-dimensional fields near the bodies~\cite{DamourJaranowskiSchafer:2001,BlanchetDamourEspositoFarese:2004,LiuYuan:2026}.
A finite contribution can survive when a pole at $d=3$ multiplies a term proportional to $d-3$.
This requires at least three insertions on the same body and first occurs at $G^5$ (Section~6).
The poles cancel within each topology.
The finite part and the local corrections depend separately on the form of the integrand, but their sum is invariant.
Near each body we split the fields into singular and smooth parts.
For the smooth parts it generally suffices to set $d=3$.
The exceptions are the $(3,9)$ and $(4,8)$ rows, which require the smooth part of $H_{12}$ in $d$ dimensions~\cite{LiuYuan:2026}.

\vskip 4pt
{\it Integration.}~Once we contract the indices, each integrand depends only on $r_1$ and $r_2$.
The fields through $\bPhi_{(3)}$ are elementary.
At higher orders we use the field equations and Green's theorem to confine the nonelementary contributions to surface terms around the bodies and at infinity~\cite{LiuYuan:2026}.
The remaining volume integrals involve only known functions.
The calculation involves logarithms, multiple polylogarithms and, in the $(4,6)$ row, integrals of modular forms.
We adapt the integration methods developed for general relativity~\cite{LiuYuan:2026} to evaluate every entry in Table~\ref{tab:C} analytically.
Constants such as $\pi^2$, $\ln2$ and $\zeta(3)$ cancel within each topology, leaving a rational number.
The cancellations of poles and transcendental constants provide two checks on the calculation, although neither tests the purely rational contributions~\cite{LiuYuan:2026}.

\vskip 8pt
\noindent{\bf 4.~Correlators from source components.}~Expanding $A^{n_{11}}B^{n_{12}}C^{n_{22}}$ in the components of $\bX_i=(\mu_i,\sigma_i)$ gives integer weights for the correlators, as in~\eqref{eq:example}.
Each monomial in the source components thus yields one linear equation for the entries of a single row.

\vskip 4pt
Table~\ref{tab:Scoef} lists the projections we use at ten and twelve insertions.
In the $(4,8)$ group, the coefficients of $\sigma_1^4\mu_2^8$ and $\mu_1^2\sigma_1^2\mu_2^8$ give $\Chat{204}=0$ and $\Chat{123}=141968/2025$.
The $\mu_1^4\mu_2^8$ term in~\eqref{eq:example} gives only the row sum.
The third projection for $(4,8)$ uses $\sigma_2\ne0$ and fixes $\Chat{042}=3816752/2025$.
The three correlators add up to $791744/405$, in agreement with $\Gb_{48}/(4!\,8!)$~\cite{LiuYuan:2026}.
In this way we determine every row in Table~\ref{tab:Scoef} independently of its known sum.
For rows with more than two topologies we compute one additional projection as a check and recover its value from the others.

\begin{table}[!ht]
\caption{\label{tab:Scoef}Source projections of $\Wc$ for rows with several topologies.
The weights follow the column order of Table~\ref{tab:C}, $n_{11}=0,1,2,3$.
For $(4,6)$, $(5,5)$, $(4,8)$, $(5,7)$ and $(6,6)$ we also compute the first two entries of each group without chain labels (Section~8).}
\footnotesize
\begin{ruledtabular}
\begin{tabular}{clll@{\hspace{2.2em}}clll}
\multicolumn{4}{c}{$N=10$} & \multicolumn{4}{c}{$N=12$}\\
$(n_1,n_2)$ & coefficient of & weights & value & $(n_1,n_2)$ & coefficient of & weights & value\\
\hline
$(2,8)$ & $\sigma_1^{2}\mu_2^{8}$ & $(0,1)$ & $0$ & $(2,10)$ & $\sigma_1^{2}\mu_2^{10}$ & $(0,1)$ & $0$\\
 & $\mu_1\sigma_1\mu_2^{7}\sigma_2$ & $(2,0)$ & $488/45$ &  & $\mu_1\sigma_1\mu_2^{9}\sigma_2$ & $(2,0)$ & $1324/105$\\
\noalign{\vskip 2.5pt}
$(3,7)$ & $\mu_1^{3}\mu_2^{5}\sigma_2^{2}$ & $(2,3)$ & $2812/15$ & $(3,9)$ & $\mu_1^{3}\mu_2^{7}\sigma_2^{2}$ & $(3,4)$ & $2312852/4725$\\
 & $\mu_1^{2}\sigma_1\mu_2^{6}\sigma_2$ & $(3,1)$ & $4148/15$ &  & $\mu_1^{2}\sigma_1\mu_2^{8}\sigma_2$ & $(3,1)$ & $2289227/4725$\\
\noalign{\vskip 2.5pt}
$(4,6)$ & $\sigma_1^{4}\mu_2^{6}$ & $(0,0,1)$ & $0$ & $(4,8)$ & $\sigma_1^{4}\mu_2^{8}$ & $(0,0,1)$ & $0$\\
 & $\mu_1^{2}\sigma_1^{2}\mu_2^{6}$ & $(0,1,2)$ & $1604/45$ &  & $\mu_1^{2}\sigma_1^{2}\mu_2^{8}$ & $(0,1,2)$ & $141968/2025$\\
 & $\mu_1^{4}\mu_2^{4}\sigma_2^{2}$ & $(1,2,3)$ & $31928/45$ &  & $\mu_1^{4}\mu_2^{6}\sigma_2^{2}$ & $(2,3,4)$ & $8059408/2025$\\
 & $\mu_1^{3}\sigma_1\mu_2^{5}\sigma_2$ & $(4,2,0)$ & $118088/45$ &  & $\mu_1^{3}\sigma_1\mu_2^{7}\sigma_2$ & $(4,2,0)$ & $5183648/675$\\
\noalign{\vskip 2.5pt}
$(5,5)$ & $\mu_1\sigma_1^{4}\mu_2^{5}$ & $(0,0,1)$ & $14/5$ & $(5,7)$ & $\mu_1\sigma_1^{4}\mu_2^{7}$ & $(0,0,1)$ & $6$\\
 & $\mu_1^{3}\sigma_1^{2}\mu_2^{5}$ & $(0,1,2)$ & $4244/15$ &  & $\mu_1^{3}\sigma_1^{2}\mu_2^{7}$ & $(0,1,2)$ & $399508/405$\\
 & $\mu_1^{4}\sigma_1\mu_2^{4}\sigma_2$ & $(5,3,1)$ & $43054/5$ &  & $\mu_1^{5}\mu_2^{5}\sigma_2^{2}$ & $(1,2,3)$ & $4940362/405$\\
 & $\mu_1^{3}\sigma_1^{2}\mu_2^{3}\sigma_2^{2}$ & $(10,4,4)$ & $250088/15$ &  & $\mu_1^{4}\sigma_1\mu_2^{6}\sigma_2$ & $(5,3,1)$ & $21905254/405$\\
\noalign{\vskip 2.5pt}
 & & & & $(6,6)$ & $\sigma_1^{6}\mu_2^{6}$ & $(0,0,0,1)$ & $0$\\
 & & & &  & $\mu_1^{2}\sigma_1^{4}\mu_2^{6}$ & $(0,0,1,3)$ & $19436/135$\\
 & & & &  & $\mu_1^{4}\sigma_1^{2}\mu_2^{6}$ & $(0,1,2,3)$ & $769912/135$\\
 & & & &  & $\mu_1^{5}\sigma_1\mu_2^{5}\sigma_2$ & $(6,4,2,0)$ & $19829464/135$\\
 & & & &  & $\mu_1^{4}\sigma_1^{2}\mu_2^{4}\sigma_2^{2}$ & $(15,7,5,9)$ & $9476108/27$%
\end{tabular}
\end{ruledtabular}
\end{table}

\vskip 4pt
General relativity fixes every row with a single entry.
In the other rows through $N=8$ we evaluate all but two correlators directly.
We extract $\Chat{031}$ from the coefficient $2\Chat{112}+\Chat{031}=406/9$ of $\mu_1^3\mu_2^3\sigma_2^2$ and $\Chat{121}$ from the coefficient $2\Chat{202}+\Chat{121}=128/9$ of $\mu_1^2\sigma_1^2\mu_2^4$.
Neither step requires a known row sum.
The ancillary file \texttt{correlators.txt} lists all correlators through twelve insertions, including those of general relativity.

\vskip 8pt
\noindent{\bf 5.~Legendre transformation.}~Once $W$ is known, restoring the nonlinear couplings requires no further integration.
We solve~\eqref{eq:stationarity} iteratively in $u_1$ and $u_2$.
We start from the isolated sources $\bX_i=u_i(1,a_{i1})$, which already yield the potential through $G^2$.
Each iteration improves the sources by one order in $G$ and, by stationarity, the potential by two.
Five iterations thus suffice to reach $G^{12}$.
The coefficient of $u_1^pu_2^q$ in $GV/r$ is $v_{pq}$ in~\eqref{eq:Vform}.

\vskip 4pt
{\it Orders in $G$.}~Stationarity also implies that, at fixed mass functions, $\delta V=-(r/G)\,\delta\Wc$ to first order, with $\delta\Wc$ evaluated at the unperturbed sources.
A nonzero correlator $\Chat{n_{11}n_{12}n_{22}}$ with $N$ insertions therefore first contributes at order $G^{N-1}$ through the term
\begin{equation}\label{eq:Sweight}
-\Chat{n_{11}n_{12}n_{22}}\,\frac{G^{N-1}}{r^{N-1}}\,m_1^{n_1}m_2^{n_2}\,(1+a_{11}^2)^{n_{11}}(1+a_{11}a_{21})^{n_{12}}(1+a_{21}^2)^{n_{22}}.
\end{equation}

\vskip 4pt
{\it Sensitivities.}~In the tree expansion of the potential, each insertion connects a correlator to a vertex from the expansion of $m_if_i$.
The $n_1$ insertions of a given correlator on body~1 attach to $n_1$ distinct vertices, each carrying a factor of $m_1$.
Hence $v_{pq}$ contains only correlators with $n_1\le p$ and $n_2\le q$.
The field at body~1 is at least linear in $m_2$, so $a_{1k}$ can enter $v_{pq}$ only for $k\le q$.
By symmetry, $a_{2k}$ requires $k\le p$.

\vskip 4pt
{\it Several scalars.}~For $K$ massless scalars with a flat field space, equation~\eqref{eq:Sfield} retains its form with $(\Phi,\phi^1,\dots,\phi^K)$ in place of the doublet.
The sources have $K+1$ components, but $\Wc$ still depends only on their scalar products, with the same correlators.
Equation~\eqref{eq:legendre} holds with $f_i=e^\Phi M_i(\varphi^1,\dots,\varphi^K)/m_i$.

\vskip 8pt
\noindent{\bf 6.~Two worked examples.}~The elementary fields in~\eqref{eq:Slabels} suffice to derive both $\Chat{101}=0$ and $\Chat{111}=2/3$.

\vskip 4pt
{\it Two insertions on each body.}~Only $\bPhi_{(1)}$ and $h_{(2)}$ enter.
Applying the field equation for $h_{(2)}$ to~\eqref{eq:SW4} gives $W_4=-(16\pi)^{-1}\int\dd^3x\,h_{(2)}^{jk}\,\partial_j\bPhi_{(1)}\cdot\partial_k\bPhi_{(1)}$.
Substituting~\eqref{eq:Slabels} and~\eqref{eq:SH}, we obtain the contribution of the $(2,2)$ row,
\begin{equation}\label{eq:Srow22}
W_4\big|_{(2,2)}=-\frac{AC}{16\pi}\int\dd^3x\,\frac{(r_1^2+r_2^2-1)^2}{4\,r_1^4r_2^4}\Big(\frac1{r_1^2}+\frac1{r_2^2}\Big)-\frac{B^2}{4\pi}\int\dd^3x\,\frac{1-(r_1+r_2)(r_1-r_2)^2}{r_1^3r_2^3}.
\end{equation}
The first integral pairs the metric perturbation of each body in isolation with the field of the other.
Its integrand is nonnegative but singular at the bodies.
To see why the integral vanishes in dimensional regularization, expand the integrand in products $r_1^{-2\xi}r_2^{-2\eta}$.
For the integer exponents that occur here, $\xi+\eta\ge3$, so the one-loop integral of each product vanishes at $d=3$.
Hence $\Chat{101}=0$.
The cancellation depends on the spatial dimension.
In $d$ dimensions the contribution of body~1 to $h_{(2)}$ involves $H_{11}^{jk}=r_1^{4-2d}\big[(d-2)\,\partial_jr_1\,\partial_kr_1-\tfrac12(d-3)\,\delta^{jk}\big]/(4-d)$ up to normalization.
The same calculation then gives $\Chat{101}=\pi^2(d-3)/32+O\big((d-3)^2\big)$.

\vskip 4pt
The second integral in~\eqref{eq:Srow22} involves the metric perturbation sourced jointly by the two bodies.
It converges and equals $8\pi$, giving $\Chat{020}=2$.
By~\eqref{eq:Sweight} this row contributes $-2(1+a_{11}a_{21})^2$ to $v_{22}$.

\vskip 4pt
{\it Three insertions on each body.}~At six insertions we also need $\bPhi_{(3)}$.
The terms proportional to $ABC$ and $B^3$ in~\eqref{eq:SW6} belong to the $(3,3)$ row.
For example, $A\,H_{11}$ in $h_{(2)}$ multiplies the gradients of $-\bX_1/r_1$ and $C\,\bX_2\,\psi_{2,22}$.
Contracting the source vectors supplies $B$, completing the product $ABC$.
Summing the contributions gives
\begin{equation}\label{eq:Srow33}
\Chat{111}=\frac73-\frac56-\frac56=\frac23,\qquad \Chat{030}=\frac{40}3.
\end{equation}
In~\eqref{eq:Srow33}, $7/3$ is the finite part obtained from~\eqref{eq:SW6}, and each body contributes a local correction of $-5/6$.
To trace these corrections, set $d=3+\epsilon$ and consider a small distance $\rho=r_i$ from either body.
When all three insertions on that body produce singular fields, the angular integral yields $-\tfrac53\,\epsilon\,\rho^{-1-2\epsilon}\,\dd\rho$ in the coefficient of $ABC$ in $W_6$.
The factor $\epsilon$ comes from the $d$-dimensional fields and the angular average, as in the corresponding calculation in general relativity~\cite{LiuYuan:2026}.
Setting $d=3$ before integration makes the two contributions $\mp\tfrac4{15}\,\rho^{-1}\,\dd\rho$ from~\eqref{eq:SW6} cancel.
Integrating over a small ball first and then taking $\epsilon\to0$ gives $5/6$ in $W_6$.
This contribution enters $\Chat{111}$ with the opposite sign because $\Wc=-W$ in these units.
The local corrections to $B^3$ vanish.

\vskip 4pt
In $\Wc$ the coefficients of $\mu_1\sigma_1^2\mu_2^3$ and $\mu_1^3\mu_2^3$ are $\Chat{111}$ and $\Chat{111}+\Chat{030}=14$, respectively.
The latter equals $\Gb_{33}/(3!)^2$ with $\Gb_{33}=504$ from general relativity~\cite{Foffa:2016rgu,DamourJaranowski:2017}.
The finite parts alone would give $47/3$.
By~\eqref{eq:Sweight} this row contributes $-14\,(1+a_{11}a_{21})^3-\tfrac23\,(1+a_{11}a_{21})(a_{11}-a_{21})^2$ to $v_{33}$.
Expanding the second term gives the first six monomials in the potential that depend on $\Chat{111}$.

\vskip 8pt
\noindent{\bf 7.~Low orders and exponential couplings.}~Through $G^4$ the only chain coefficient left undetermined by general relativity is $\Chat{101}$, which vanishes.
For general mass functions we obtain
\begin{align}
v_{11}&=-1-a_{11}a_{21},\nonumber\\
v_{21}&=\tfrac{1}{2}+a_{11}a_{21}+\tfrac{1}{2}a_{11}^{2}a_{22},\nonumber\\
v_{31}&=-\tfrac{1}{2}-\tfrac{5}{6}a_{11}a_{21}-\tfrac{1}{3}a_{11}^{2}-\tfrac{1}{2}a_{11}^{2}a_{22}-\tfrac{1}{3}a_{11}^{3}a_{21}-\tfrac{1}{6}a_{11}^{3}a_{23},\nonumber\\
v_{22}&=-3-7a_{11}a_{21}-a_{11}^{2}a_{22}-a_{12}a_{21}^{2}-3a_{11}^{2}a_{21}^{2}-a_{11}a_{12}a_{21}a_{22},\nonumber\\
v_{41}&=\tfrac{3}{8}+\tfrac{5}{6}a_{11}a_{21}+\tfrac{1}{3}a_{11}^{2}+\tfrac{7}{12}a_{11}^{2}a_{22}+\tfrac{2}{3}a_{11}^{3}a_{21}+\tfrac{1}{6}a_{11}^{3}a_{23}+\tfrac{1}{3}a_{11}^{4}a_{22}+\tfrac{1}{24}a_{11}^{4}a_{24},\nonumber\\
v_{32}&=6+18a_{11}a_{21}+a_{11}^{2}+\tfrac{2}{3}a_{11}a_{12}a_{21}+\tfrac{13}{2}a_{11}^{2}a_{22}+\tfrac{4}{3}a_{12}a_{21}^{2}+\tfrac{67}{6}a_{11}^{2}a_{21}^{2}+\tfrac{4}{3}a_{11}^{3}a_{21}+2a_{11}a_{12}a_{21}a_{22}\nonumber\\
&\quad{}+\tfrac{1}{2}a_{11}^{3}a_{23}+a_{11}^{2}a_{12}a_{21}^{2}+\tfrac{11}{2}a_{11}^{3}a_{21}a_{22}+\tfrac{1}{2}a_{11}^{2}a_{12}a_{21}a_{23}+\tfrac{1}{2}a_{11}^{2}a_{12}a_{22}^{2},%
\label{eq:Slow}
\end{align}
and the coefficients with $p<q$ follow by exchanging the bodies.
The ancillary file \texttt{potential.txt} contains all 78 polynomials $v_{pq}$ through $G^{12}$, comprising $28\,460$ terms.
In the file, \texttt{a11} stands for $a_{11}$ and \texttt{a110} for $a_{1,10}$.
We give the potential in standard harmonic gauge with the acceleration terms retained in the full Lagrangian.
Eliminating them with the equations of motion changes the static terms, so a direct comparison requires the same gauge and treatment of accelerations.
Table~\ref{tab:Sterms} shows how many terms at each order require more information than the row sums provide.

\vskip 4pt
{\it Exponential couplings.}~When $M_i=m_i e^{a_{i1}\phi}$, we have $f_i=e^{\bm a_i\cdot\bPhi}$ with constant vectors $\bm a_i=(1,a_{i1})$.
The source $\bs_i$ remains parallel to $\bm a_i$ in any field.
The potential then depends on the scalar couplings only through the products $\lambda_{ij}=\bm a_i\cdot\bm a_j=1+a_{i1}a_{j1}$.
Through $G^5$ we find
\begin{align}
v_{11}&=-\lambda_{12},\qquad v_{21}=\tfrac{1}{2}\lambda_{12}^{2},\qquad v_{31}=-\tfrac{1}{3}\lambda_{11}\lambda_{12}-\tfrac{1}{6}\lambda_{12}^{3},\nonumber\\
v_{22}&=-2\lambda_{12}^{2}-\lambda_{12}^{3},\qquad v_{41}=\tfrac{1}{3}\lambda_{11}\lambda_{12}^{2}+\tfrac{1}{24}\lambda_{12}^{4},\nonumber\\
v_{32}&=\lambda_{11}\lambda_{12}^{2}+4\lambda_{12}^{3}+\lambda_{12}^{4},\qquad v_{51}=-\tfrac{1}{5}\lambda_{11}^{2}\lambda_{12}-\tfrac{1}{6}\lambda_{11}\lambda_{12}^{3}-\tfrac{1}{120}\lambda_{12}^{5},\nonumber\\
v_{42}&=-\tfrac{10}{3}\lambda_{11}\lambda_{12}^{2}-\tfrac{7}{3}\lambda_{11}\lambda_{12}^{3}-4\lambda_{12}^{4}-\tfrac{2}{3}\lambda_{12}^{5},\nonumber\\
v_{33}&=-\tfrac{2}{3}\lambda_{11}\lambda_{12}\lambda_{22}-\tfrac{3}{2}\lambda_{11}\lambda_{12}^{3}-\tfrac{40}{3}\lambda_{12}^{3}-\tfrac{3}{2}\lambda_{12}^{3}\lambda_{22}-16\lambda_{12}^{4}-\tfrac{9}{4}\lambda_{12}^{5}.%
\label{eq:Sexp}
\end{align}

\vskip 4pt
The exponents in $\lambda_{11}^{k_{11}}\lambda_{12}^{k_{12}}\lambda_{22}^{k_{22}}$ count the chains of each type.
A tree with $J$ correlators, $p$ vertices on body~1 and $q$ on body~2 has $J+p+q-1$ insertions.
Since each chain uses two insertions, $J=2(k_{11}+k_{12}+k_{22})-p-q+1$.
Every vertex on either body carries at least one insertion.
Moreover, $J\le k_{12}$ because each nonzero correlator through $N=12$ contains at least one chain connecting the bodies.
Together these facts restrict $v_{pq}$ to monomials with $2k_{11}+k_{12}\ge p$, $2k_{22}+k_{12}\ge q$ and $2k_{11}+k_{12}+2k_{22}\le p+q-1$.
All 882 allowed monomials occur through $G^{12}$.
Since the inequalities imply $k_{12}\ge1$, each term contains $\lambda_{12}$ and vanishes for orthogonal charge vectors, $a_{11}a_{21}=-1$.

\vskip 4pt
For a single scalar the three products satisfy $(\lambda_{12}-1)^2=(\lambda_{11}-1)(\lambda_{22}-1)$.
Treating the three products as independent gives coefficients that also apply to several massless scalars with a flat field space.
The additional components of $\bm a_i$ are then the corresponding scalar charges per unit mass.

\vskip 4pt
{\it Orthogonal sources.}~The stationarity conditions~\eqref{eq:stationarity} explain why the local fields can remain nonzero even when the force vanishes.
Every term in $W$ through $N=12$ contains $B$.
At $B=0$ only terms linear in $B$ contribute to $\partial W/\partial\bs_i$, so $\bPhi_1$ is parallel to $\bs_2$ and $\bPhi_2$ to $\bs_1$.
It follows that $\bs_i\cdot\bPhi_i=0$ and~\eqref{eq:legendre} reduces to $V=\sum_i m_i[f_i(\bPhi_i)-1]$.
For general mass functions this sum need not vanish.
For exponential couplings $\bs_i=m_if_i\bm a_i$, so $\bm a_i\cdot\bPhi_i=0$ and $f_i=1$ on both bodies.

\begin{table}[!ht]
\caption{\label{tab:Sterms}Number of nonzero monomials at each order in $G$.
For general mass functions the first row counts all terms in the sensitivities $a_{ik}$.
The row sums alone leave $16\,589$ of these terms undetermined (second row).
The nine zeros fix $8143$ of them.
The third row counts the remaining $8446$, which depend on the thirteen coefficients in bold in Table~\ref{tab:C}.
For exponential couplings the last row counts monomials in $\lambda_{11}$, $\lambda_{12}$ and $\lambda_{22}$ without imposing the single-scalar relation.}
\footnotesize
\begin{ruledtabular}
\begin{tabular}{lccccccccccccc}
 & $G$ & $G^2$ & $G^3$ & $G^4$ & $G^5$ & $G^6$ & $G^7$ & $G^8$ & $G^9$ & $G^{10}$ & $G^{11}$ & $G^{12}$ & sum\\
\hline
all terms & $2$ & $6$ & $18$ & $44$ & $106$ & $236$ & $507$ & $1036$ & $2055$ & $3926$ & $7304$ & $13\,220$ & $28\,460$\\
undetermined by the row sums & $0$ & $0$ & $1$ & $10$ & $34$ & $96$ & $233$ & $524$ & $1104$ & $2224$ & $4303$ & $8060$ & $16\,589$\\
still undetermined after the nine zeros & $0$ & $0$ & $0$ & $0$ & $6$ & $26$ & $82$ & $212$ & $497$ & $1076$ & $2211$ & $4336$ & $8446$\\
exponential couplings & $1$ & $2$ & $6$ & $10$ & $20$ & $30$ & $50$ & $70$ & $105$ & $140$ & $196$ & $252$ & $882$%
\end{tabular}
\end{ruledtabular}
\end{table}

\vskip 8pt
\noindent{\bf 8.~Checks.}~A correct row sum can conceal an error in the distribution of contributions among chain patterns.
We therefore distinguish checks of the sums from those that resolve individual entries.

\vskip 4pt
{\it Row sums and nonlinear response.}~Setting all $a_{ik}=0$ recovers the static potential of general relativity through $G^{12}$~\cite{Foffa:2019hrb,Brunello:2025gpf,Brunello:2026anu,LiuYuan:2026}.
For equal exponential couplings the potential agrees with the one derived from the row sums alone.
Redistributing a fixed sum among the entries of a row changes $\Wc$ by a multiple of $AC-B^2$.
In both limits this determinant vanishes because the charge vectors are parallel.

\vskip 4pt
For arbitrary sensitivities $a_{2k}$, the terms linear in $m_2$ agree through $G^{12}$ with the expansion of $m_2[f_2(\bPhi)-1]$, the energy of the test body minus its rest energy.
Here $\bPhi=-(1,a_{11})\,\artanh\!\big(\sqrt{\lambda_{11}}\,u_1\big)/\sqrt{\lambda_{11}}$ is the exact field of body~1~\cite{Fisher:1948yn,Janis:1968zz}.
This limit probes only rows with a single entry.
For $n_2=1$ the formula for $n_{12}=1$ reduces to $(N-2)!/(n_1!\,n_2!)=1/(N-1)$, precisely the coefficient of $z^{N-1}$ in $\artanh z$.

\vskip 4pt
{\it Comparison with Feynman integrals.}~Agreement through $G^6$ with the Feynman integral calculation~\cite{Almeida:2026stat} tests both $\Chat{101}=\Chat{102}=0$ and the individual entries of the $(3,3)$ row.
Changing the split between $\Chat{111}$ and $\Chat{030}$ at fixed sum would alter six terms at $G^5$ and 26 at $G^6$.

\vskip 4pt
{\it Source projections without chain labels.}~An incorrect label could leave both the row sum and the internal consistency of Table~\ref{tab:Scoef} intact.
At $N=10$ and $12$ we therefore solve the field equations again for selected sources, omitting the chain labels.
In most cases we evaluate~\eqref{eq:SE} directly, without using the field equations to simplify the integrand.
Orthogonal sources ($B=0$) isolate patterns with $n_{12}=0$.
For complex sources we use the symmetric bilinear product, without complex conjugation.
Thus $\bX_1\propto(1,\mathrm i)$ gives $A=0$, selecting patterns with $n_{11}=0$.

\vskip 4pt
For example, in the $(6,6)$ row these two projections yield $\Chat{303}$ and $\Chat{060}$, respectively.
We also compute the coefficient of $\mu_1^2\sigma_1^4\mu_2^6$, which equals $\Chat{222}+3\Chat{303}$.
This fixes $\Chat{222}$, leaving $\Chat{141}$ to be determined by the row sum.
Together with the known sums, the full set of source projections determines all 15 independent coefficients left open at these two orders.
For the ten projections also listed in Table~\ref{tab:Scoef}, the two calculations agree exactly.

\vskip 4pt
{\it Direct evaluation of chain patterns.}~Starting from~\eqref{eq:SW4}-\eqref{eq:SW12}, we evaluate each pattern separately or, at $N=10$, vary $B$ at $A=C=1$.
For the nonelementary parts of the fields we use a mode expansion in prolate spheroidal coordinates through $N=10$ and a grid in the same coordinates at $N=12$.
Through $N=8$ we use lattice reduction~\cite{Lenstra:1982eee} to infer closed forms for the summands and test them on additional modes.
Summing these expressions reproduces the corresponding entries of Table~\ref{tab:C} exactly.
Independent numerical sums agree to more than 50 digits.

\vskip 4pt
At $N=10$ we use the known row sums for $(4,6)$ and $(5,5)$ and find absolute differences below $10^{-20}$.
At $N=12$ the absolute differences for the vanishing entries are below $10^{-12}$, and the relative differences for the six nonzero coefficients beyond the row sums are below $10^{-11}$.
We use FLINT~\cite{FLINT} for exact arithmetic and FORM~\cite{Vermaseren:2000FORM} to generate the integrands.


\begin{thebibliography}{100}\itemsep=0.7mm\small

\bibitem{LIGOScientific:2016aoc}
{\scshape LIGO Scientific, Virgo} collaboration, \emph{{Observation of
  Gravitational Waves from a Binary Black Hole Merger}},
  \href{https://doi.org/10.1103/PhysRevLett.116.061102}{\emph{Phys. Rev. Lett.}
  {\bfseries 116} (2016) 061102}
  [\href{https://arxiv.org/abs/1602.03837}{{\ttfamily 1602.03837}}].

\bibitem{LIGOScientific:2016lio}
{\scshape LIGO Scientific, Virgo} collaboration, \emph{{Tests of general
  relativity with GW150914}},
  \href{https://doi.org/10.1103/PhysRevLett.116.221101}{\emph{Phys. Rev. Lett.}
  {\bfseries 116} (2016) 221101}
  [\href{https://arxiv.org/abs/1602.03841}{{\ttfamily 1602.03841}}].

\bibitem{LIGOScientific:2018dkp}
{\scshape LIGO Scientific, Virgo} collaboration, \emph{{Tests of General
  Relativity with GW170817}},
  \href{https://doi.org/10.1103/PhysRevLett.123.011102}{\emph{Phys. Rev. Lett.}
  {\bfseries 123} (2019) 011102}
  [\href{https://arxiv.org/abs/1811.00364}{{\ttfamily 1811.00364}}].

\bibitem{LIGOScientific:2021sio}
{\scshape LIGO Scientific, Virgo, KAGRA} collaboration, \emph{{Tests of General
  Relativity with GWTC-3}},
  \href{https://doi.org/10.1103/PhysRevD.112.084080}{\emph{Phys. Rev. D}
  {\bfseries 112} (2025) 084080}
  [\href{https://arxiv.org/abs/2112.06861}{{\ttfamily 2112.06861}}].

\bibitem{LIGOScientific:2025wao}
{\scshape LIGO Scientific, Virgo, KAGRA} collaboration, \emph{{Black Hole
  Spectroscopy and Tests of General Relativity with GW250114}},
  \href{https://doi.org/10.1103/6c61-fm1n}{\emph{Phys. Rev. Lett.} {\bfseries
  136} (2026) 041403} [\href{https://arxiv.org/abs/2509.08099}{{\ttfamily
  2509.08099}}].

\bibitem{Maggiore:2019uih}
M.~Maggiore et~al., \emph{{Science Case for the Einstein Telescope}},
  \href{https://doi.org/10.1088/1475-7516/2020/03/050}{\emph{JCAP} {\bfseries
  03} (2020) 050} [\href{https://arxiv.org/abs/1912.02622}{{\ttfamily
  1912.02622}}].

\bibitem{Reitze:2019iox}
D.~Reitze et~al., \emph{{Cosmic Explorer: The U.S. Contribution to
  Gravitational-Wave Astronomy beyond LIGO}}, {\emph{Bull. Am. Astron. Soc.}
  {\bfseries 51} (2019) 035}
  [\href{https://arxiv.org/abs/1907.04833}{{\ttfamily 1907.04833}}].

\bibitem{Purrer:2019jcp}
M.~P{\"u}rrer and C.-J. Haster, \emph{Gravitational waveform accuracy
  requirements for future ground-based detectors},
  \href{https://doi.org/10.1103/PhysRevResearch.2.023151}{\emph{Phys. Rev.
  Research} {\bfseries 2} (2020) 023151}
  [\href{https://arxiv.org/abs/1912.10055}{{\ttfamily 1912.10055}}].

\bibitem{Jordan:1959eg}
P.~Jordan, \emph{{Zum gegenw\"artigen Stand der Diracschen kosmologischen
  Hypothesen}}, \href{https://doi.org/10.1007/BF01375155}{\emph{Z. Phys.}
  {\bfseries 157} (1959) 112}.

\bibitem{Fierz:1956zz}
M.~Fierz, \emph{{\"Uber die physikalische Deutung der erweiterten
  Gravitationstheorie P. Jordans}},
  \href{https://doi.org/10.5169/seals-112699}{\emph{Helv. Phys. Acta}
  {\bfseries 29} (1956) 128}.

\bibitem{Brans:1961sx}
C.~Brans and R.~H. Dicke, \emph{{Mach's principle and a relativistic theory of
  gravitation}}, \href{https://doi.org/10.1103/PhysRev.124.925}{\emph{Phys.
  Rev.} {\bfseries 124} (1961) 925}.

\bibitem{Bergmann:1968ve}
P.~G. Bergmann, \emph{{Comments on the scalar-tensor theory}},
  \href{https://doi.org/10.1007/BF00668828}{\emph{Int. J. Theor. Phys.}
  {\bfseries 1} (1968) 25}.

\bibitem{Wagoner:1970vr}
R.~V. Wagoner, \emph{{Scalar-tensor theory and gravitational waves}},
  \href{https://doi.org/10.1103/PhysRevD.1.3209}{\emph{Phys. Rev. D} {\bfseries
  1} (1970) 3209}.

\bibitem{Nordtvedt:1970uv}
K.~Nordtvedt, Jr., \emph{{Post-Newtonian metric for a general class of
  scalar-tensor gravitational theories and observational consequences}},
  \href{https://doi.org/10.1086/150607}{\emph{Astrophys. J.} {\bfseries 161}
  (1970) 1059}.

\bibitem{Eardley:1975fgi}
D.~M. Eardley, \emph{{Observable effects of a scalar gravitational field in a
  binary pulsar}}, \href{https://doi.org/10.1086/181744}{\emph{Astrophys. J.}
  {\bfseries 196} (1975) L59}.

\bibitem{Will:1989sk}
C.~M. Will and H.~W. Zaglauer, \emph{{Gravitational Radiation, Close Binary
  Systems, and the Brans-Dicke Theory of Gravity}},
  \href{https://doi.org/10.1086/168016}{\emph{Astrophys. J.} {\bfseries 346}
  (1989) 366}.

\bibitem{Damour:1992we}
T.~Damour and G.~Esposito-Far{\`e}se, \emph{{Tensor-multi-scalar theories of
  gravitation}}, \href{https://doi.org/10.1088/0264-9381/9/9/015}{\emph{Class.
  Quant. Grav.} {\bfseries 9} (1992) 2093}.

\bibitem{Fujii:2003pa}
Y.~Fujii and K.~Maeda, \emph{{The scalar-tensor theory of gravitation}},
  Cambridge Monographs on Mathematical Physics. Cambridge University Press,
  2003,
  \href{https://doi.org/10.1017/CBO9780511535093}{10.1017/CBO9780511535093}.

\bibitem{Bertotti:2003rm}
B.~Bertotti, L.~Iess and P.~Tortora, \emph{{A test of general relativity using
  radio links with the Cassini spacecraft}},
  \href{https://doi.org/10.1038/nature01997}{\emph{Nature} {\bfseries 425}
  (2003) 374}.

\bibitem{Will:2014kxa}
C.~M. Will, \emph{{The Confrontation between General Relativity and
  Experiment}}, \href{https://doi.org/10.12942/lrr-2014-4}{\emph{Living Rev.
  Rel.} {\bfseries 17} (2014) 4}
  [\href{https://arxiv.org/abs/1403.7377}{{\ttfamily 1403.7377}}].

\bibitem{Damour:1993hw}
T.~Damour and G.~Esposito-Far{\`e}se, \emph{{Nonperturbative strong-field
  effects in tensor-scalar theories of gravitation}},
  \href{https://doi.org/10.1103/PhysRevLett.70.2220}{\emph{Phys. Rev. Lett.}
  {\bfseries 70} (1993) 2220}.

\bibitem{Damour:1996ke}
T.~Damour and G.~Esposito-Far{\`e}se, \emph{{Tensor-scalar gravity and binary
  pulsar experiments}},
  \href{https://doi.org/10.1103/PhysRevD.54.1474}{\emph{Phys. Rev. D}
  {\bfseries 54} (1996) 1474}
  [\href{https://arxiv.org/abs/gr-qc/9602056}{{\ttfamily gr-qc/9602056}}].

\bibitem{Freire:2012mg}
P.~C.~C. Freire, N.~Wex, G.~Esposito-Far{\`e}se, J.~P.~W. Verbiest, M.~Bailes,
  B.~A. Jacoby et~al., \emph{{The relativistic pulsar-white dwarf binary PSR
  J1738+0333 II. The most stringent test of scalar-tensor gravity}},
  \href{https://doi.org/10.1111/j.1365-2966.2012.21253.x}{\emph{Mon. Not. Roy.
  Astron. Soc.} {\bfseries 423} (2012) 3328}
  [\href{https://arxiv.org/abs/1205.1450}{{\ttfamily 1205.1450}}].

\bibitem{Zhao:2022vig}
J.~Zhao, P.~C.~C. Freire, M.~Kramer, L.~Shao and N.~Wex, \emph{{Closing a
  spontaneous-scalarization window with binary pulsars}},
  \href{https://doi.org/10.1088/1361-6382/ac69a3}{\emph{Class. Quant. Grav.}
  {\bfseries 39} (2022) 11LT01}
  [\href{https://arxiv.org/abs/2201.03771}{{\ttfamily 2201.03771}}].

\bibitem{Barausse:2012da}
E.~Barausse, C.~Palenzuela, M.~Ponce and L.~Lehner, \emph{{Neutron-star mergers
  in scalar-tensor theories of gravity}},
  \href{https://doi.org/10.1103/PhysRevD.87.081506}{\emph{Phys. Rev. D}
  {\bfseries 87} (2013) 081506}
  [\href{https://arxiv.org/abs/1212.5053}{{\ttfamily 1212.5053}}].

\bibitem{Palenzuela:2013hsa}
C.~Palenzuela, E.~Barausse, M.~Ponce and L.~Lehner, \emph{{Dynamical
  scalarization of neutron stars in scalar-tensor gravity theories}},
  \href{https://doi.org/10.1103/PhysRevD.89.044024}{\emph{Phys. Rev. D}
  {\bfseries 89} (2014) 044024}
  [\href{https://arxiv.org/abs/1310.4481}{{\ttfamily 1310.4481}}].

\bibitem{Chase:1970omy}
J.~E. Chase, \emph{{Event horizons in static scalar-vacuum space-times}},
  \href{https://doi.org/10.1007/BF01646635}{\emph{Commun. Math. Phys.}
  {\bfseries 19} (1970) 276}.

\bibitem{Hawking:1972qk}
S.~W. Hawking, \emph{{Black holes in the Brans-Dicke theory of gravitation}},
  \href{https://doi.org/10.1007/BF01877518}{\emph{Commun. Math. Phys.}
  {\bfseries 25} (1972) 167}.

\bibitem{Sotiriou:2011dz}
T.~P. Sotiriou and V.~Faraoni, \emph{{Black holes in scalar-tensor gravity}},
  \href{https://doi.org/10.1103/PhysRevLett.108.081103}{\emph{Phys. Rev. Lett.}
  {\bfseries 108} (2012) 081103}
  [\href{https://arxiv.org/abs/1109.6324}{{\ttfamily 1109.6324}}].

\bibitem{Einstein:1938yz}
A.~Einstein, L.~Infeld and B.~Hoffmann, \emph{{The Gravitational Equations and
  the Problem of Motion}}, \href{https://doi.org/10.2307/1968714}{\emph{Annals
  Math.} {\bfseries 39} (1938) 65}.

\bibitem{Goldberger:2004jt}
W.~D. Goldberger and I.~Z. Rothstein, \emph{{An effective field theory of
  gravity for extended objects}},
  \href{https://doi.org/10.1103/PhysRevD.73.104029}{\emph{Phys. Rev. D}
  {\bfseries 73} (2006) 104029}
  [\href{https://arxiv.org/abs/hep-th/0409156}{{\ttfamily hep-th/0409156}}].

\bibitem{Porto:2016pyg}
R.~A. Porto, \emph{{The effective field theorist's approach to gravitational
  dynamics}}, \href{https://doi.org/10.1016/j.physrep.2016.04.003}{\emph{Phys.
  Rept.} {\bfseries 633} (2016) 1}
  [\href{https://arxiv.org/abs/1601.04914}{{\ttfamily 1601.04914}}].

\bibitem{Levi:2018nxp}
M.~Levi, \emph{{Effective Field Theories of Post-Newtonian Gravity: A
  comprehensive review}},
  \href{https://doi.org/10.1088/1361-6633/ab12bc}{\emph{Rept. Prog. Phys.}
  {\bfseries 83} (2020) 075901}
  [\href{https://arxiv.org/abs/1807.01699}{{\ttfamily 1807.01699}}].

\bibitem{Damour:1995kt}
T.~Damour and G.~Esposito-Far{\`e}se, \emph{{Testing gravity to second
  post-Newtonian order: A field theory approach}},
  \href{https://doi.org/10.1103/PhysRevD.53.5541}{\emph{Phys. Rev. D}
  {\bfseries 53} (1996) 5541}
  [\href{https://arxiv.org/abs/gr-qc/9506063}{{\ttfamily gr-qc/9506063}}].

\bibitem{Blanchet:2024LRR}
L.~Blanchet, \emph{{Post-Newtonian theory for gravitational waves}},
  \href{https://doi.org/10.1007/s41114-024-00050-z}{\emph{Living Rev. Rel.}
  {\bfseries 27} (2024) 4} [\href{https://arxiv.org/abs/1310.1528}{{\ttfamily
  1310.1528}}].

\bibitem{Schafer:2018kuf}
G.~Sch{\"a}fer and P.~Jaranowski, \emph{{Hamiltonian formulation of general
  relativity and post-Newtonian dynamics of compact binaries}},
  \href{https://doi.org/10.1007/s41114-024-00048-7}{\emph{Living Rev. Rel.}
  {\bfseries 27} (2024) 2} [\href{https://arxiv.org/abs/1805.07240}{{\ttfamily
  1805.07240}}].

\bibitem{Sennett:2016klh}
N.~Sennett, S.~Marsat and A.~Buonanno, \emph{{Gravitational waveforms in
  scalar-tensor gravity at 2PN relative order}},
  \href{https://doi.org/10.1103/PhysRevD.94.084003}{\emph{Phys. Rev. D}
  {\bfseries 94} (2016) 084003}
  [\href{https://arxiv.org/abs/1607.01420}{{\ttfamily 1607.01420}}].

\bibitem{Bernard:2018ivi}
L.~Bernard, \emph{{Dynamics of compact binary systems in scalar-tensor
  theories: II. Center-of-mass and conserved quantities to 3PN order}},
  \href{https://doi.org/10.1103/PhysRevD.99.044047}{\emph{Phys. Rev. D}
  {\bfseries 99} (2019) 044047}
  [\href{https://arxiv.org/abs/1812.04169}{{\ttfamily 1812.04169}}].

\bibitem{Bernard:2022noq}
L.~Bernard, L.~Blanchet and D.~Trestini, \emph{{Gravitational waves in
  scalar-tensor theory to one-and-a-half post-Newtonian order}},
  \href{https://doi.org/10.1088/1475-7516/2022/08/008}{\emph{JCAP} {\bfseries
  08} (2022) 008} [\href{https://arxiv.org/abs/2201.10924}{{\ttfamily
  2201.10924}}].

\bibitem{DamourJaranowskiSchafer:2014}
T.~Damour, P.~Jaranowski and G.~Sch{\"a}fer, \emph{{Nonlocal-in-time action for
  the fourth post-Newtonian conservative dynamics of two-body systems}},
  \href{https://doi.org/10.1103/PhysRevD.89.064058}{\emph{Phys. Rev. D}
  {\bfseries 89} (2014) 064058}
  [\href{https://arxiv.org/abs/1401.4548}{{\ttfamily 1401.4548}}].

\bibitem{BernardEtAl:2016}
L.~Bernard, L.~Blanchet, A.~Boh{\'e}, G.~Faye and S.~Marsat, \emph{{Fokker
  action of nonspinning compact binaries at the fourth post-Newtonian
  approximation}},
  \href{https://doi.org/10.1103/PhysRevD.93.084037}{\emph{Phys. Rev. D}
  {\bfseries 93} (2016) 084037}
  [\href{https://arxiv.org/abs/1512.02876}{{\ttfamily 1512.02876}}].

\bibitem{Marchand:2017pir}
T.~Marchand, L.~Bernard, L.~Blanchet and G.~Faye, \emph{{Ambiguity-free
  completion of the equations of motion of compact binary systems at the fourth
  post-Newtonian order}},
  \href{https://doi.org/10.1103/PhysRevD.97.044023}{\emph{Phys. Rev. D}
  {\bfseries 97} (2018) 044023}
  [\href{https://arxiv.org/abs/1707.09289}{{\ttfamily 1707.09289}}].

\bibitem{FoffaSturani:2019}
S.~Foffa and R.~Sturani, \emph{{Conservative dynamics of binary systems to
  fourth post-Newtonian order in the EFT approach. I. Regularized Lagrangian}},
  \href{https://doi.org/10.1103/PhysRevD.100.024047}{\emph{Phys. Rev. D}
  {\bfseries 100} (2019) 024047}
  [\href{https://arxiv.org/abs/1903.05113}{{\ttfamily 1903.05113}}].

\bibitem{FoffaPortoRothsteinSturani:2019}
S.~Foffa, R.~A. Porto, I.~Z. Rothstein and R.~Sturani, \emph{{Conservative
  dynamics of binary systems to fourth post-Newtonian order in the EFT
  approach. II. Renormalized Lagrangian}},
  \href{https://doi.org/10.1103/PhysRevD.100.024048}{\emph{Phys. Rev. D}
  {\bfseries 100} (2019) 024048}
  [\href{https://arxiv.org/abs/1903.05118}{{\ttfamily 1903.05118}}].

\bibitem{Bini:2019nra}
D.~Bini, T.~Damour and A.~Geralico, \emph{{Novel approach to binary dynamics:
  application to the fifth post-Newtonian level}},
  \href{https://doi.org/10.1103/PhysRevLett.123.231104}{\emph{Phys. Rev. Lett.}
  {\bfseries 123} (2019) 231104}
  [\href{https://arxiv.org/abs/1909.02375}{{\ttfamily 1909.02375}}].

\bibitem{Bini:2020wpo}
D.~Bini, T.~Damour and A.~Geralico, \emph{{Binary dynamics at the fifth and
  fifth-and-a-half post-Newtonian orders}},
  \href{https://doi.org/10.1103/PhysRevD.102.024062}{\emph{Phys. Rev. D}
  {\bfseries 102} (2020) 024062}
  [\href{https://arxiv.org/abs/2003.11891}{{\ttfamily 2003.11891}}].

\bibitem{Almeida:2021xwn}
G.~L. Almeida, S.~Foffa and R.~Sturani, \emph{{Tail contributions to
  gravitational conservative dynamics}},
  \href{https://doi.org/10.1103/PhysRevD.104.124075}{\emph{Phys. Rev. D}
  {\bfseries 104} (2021) 124075}
  [\href{https://arxiv.org/abs/2110.14146}{{\ttfamily 2110.14146}}].

\bibitem{Blumlein:2021txe}
J.~Bl{\"u}mlein, A.~Maier, P.~Marquard and G.~Sch{\"a}fer, \emph{{The
  fifth-order post-Newtonian Hamiltonian dynamics of two-body systems from an
  effective field theory approach}},
  \href{https://doi.org/10.1016/j.nuclphysb.2022.115900}{\emph{Nucl. Phys. B}
  {\bfseries 983} (2022) 115900}
  [\href{https://arxiv.org/abs/2110.13822}{{\ttfamily 2110.13822}}].

\bibitem{Porto:2024cwd}
R.~A. Porto, M.~M. Riva and Z.~Yang, \emph{{Nonlinear gravitational radiation
  reaction: failed tail, memories \& squares}},
  \href{https://doi.org/10.1007/JHEP04(2025)050}{\emph{JHEP} {\bfseries 04}
  (2025) 050} [\href{https://arxiv.org/abs/2409.05860}{{\ttfamily
  2409.05860}}].

\bibitem{PortoRiva:2026}
R.~A. Porto and M.~M. Riva, \emph{{Black hole dynamics at fifth post-Newtonian
  order}}, \href{https://doi.org/10.1007/JHEP09(2026)075}{\emph{JHEP}
  {\bfseries 09} (2026) 075}
  [\href{https://arxiv.org/abs/2604.09545}{{\ttfamily 2604.09545}}].

\bibitem{BernEtAl:2019PM}
Z.~Bern, C.~Cheung, R.~Roiban, C.-H. Shen, M.~P. Solon and M.~Zeng,
  \emph{{Scattering Amplitudes and the Conservative Hamiltonian for Binary
  Systems at Third Post-Minkowskian Order}},
  \href{https://doi.org/10.1103/PhysRevLett.122.201603}{\emph{Phys. Rev. Lett.}
  {\bfseries 122} (2019) 201603}
  [\href{https://arxiv.org/abs/1901.04424}{{\ttfamily 1901.04424}}].

\bibitem{KalinLiuPorto:2020}
G.~K{\"a}lin, Z.~Liu and R.~A. Porto, \emph{{Conservative Dynamics of Binary
  Systems to Third Post-Minkowskian Order from the Effective Field Theory
  Approach}}, \href{https://doi.org/10.1103/PhysRevLett.125.261103}{\emph{Phys.
  Rev. Lett.} {\bfseries 125} (2020) 261103}
  [\href{https://arxiv.org/abs/2007.04977}{{\ttfamily 2007.04977}}].

\bibitem{BernEtAl:2022PM}
Z.~Bern, J.~Parra-Martinez, R.~Roiban, M.~S. Ruf, C.-H. Shen, M.~P. Solon
  et~al., \emph{{Scattering Amplitudes, the Tail Effect, and Conservative
  Binary Dynamics at $\mathcal{O}(G^4)$}},
  \href{https://doi.org/10.1103/PhysRevLett.128.161103}{\emph{Phys. Rev. Lett.}
  {\bfseries 128} (2022) 161103}
  [\href{https://arxiv.org/abs/2112.10750}{{\ttfamily 2112.10750}}].

\bibitem{DlapaEtAl:2022PM}
C.~Dlapa, G.~K{\"a}lin, Z.~Liu and R.~A. Porto, \emph{{Conservative Dynamics of
  Binary Systems at Fourth Post-Minkowskian Order in the Large-Eccentricity
  Expansion}},
  \href{https://doi.org/10.1103/PhysRevLett.128.161104}{\emph{Phys. Rev. Lett.}
  {\bfseries 128} (2022) 161104}
  [\href{https://arxiv.org/abs/2112.11296}{{\ttfamily 2112.11296}}].

\bibitem{DlapaEtAl:2023PM}
C.~Dlapa, G.~K{\"a}lin, Z.~Liu, J.~Neef and R.~A. Porto, \emph{{Radiation
  Reaction and Gravitational Waves at Fourth Post-Minkowskian Order}},
  \href{https://doi.org/10.1103/PhysRevLett.130.101401}{\emph{Phys. Rev. Lett.}
  {\bfseries 130} (2023) 101401}
  [\href{https://arxiv.org/abs/2210.05541}{{\ttfamily 2210.05541}}].

\bibitem{DamgaardEtAl:2023PM4}
P.~H. Damgaard, E.~R. Hansen, L.~Plant{\'e} and P.~Vanhove, \emph{{Classical
  observables from the exponential representation of the gravitational
  S-matrix}}, \href{https://doi.org/10.1007/JHEP09(2023)183}{\emph{JHEP}
  {\bfseries 09} (2023) 183}
  [\href{https://arxiv.org/abs/2307.04746}{{\ttfamily 2307.04746}}].

\bibitem{JakobsenEtAl:2023PM4}
G.~U. Jakobsen, G.~Mogull, J.~Plefka and B.~Sauer, \emph{{Dissipative
  Scattering of Spinning Black Holes at Fourth Post-Minkowskian Order}},
  \href{https://doi.org/10.1103/PhysRevLett.131.241402}{\emph{Phys. Rev. Lett.}
  {\bfseries 131} (2023) 241402}
  [\href{https://arxiv.org/abs/2308.11514}{{\ttfamily 2308.11514}}].

\bibitem{DriesseEtAl:2025PM}
M.~Driesse, G.~U. Jakobsen, A.~Klemm, G.~Mogull, C.~Nega, J.~Plefka et~al.,
  \emph{{Emergence of Calabi-Yau manifolds in high-precision black-hole
  scattering}}, \href{https://doi.org/10.1038/s41586-025-08984-2}{\emph{Nature}
  {\bfseries 641} (2025) 603}
  [\href{https://arxiv.org/abs/2411.11846}{{\ttfamily 2411.11846}}].

\bibitem{DlapaEtAl:2025PM5}
C.~Dlapa, G.~K{\"a}lin, Z.~Liu and R.~A. Porto, \emph{{Local-in-Time
  Conservative Binary Dynamics at Fifth Post-Minkowskian and First Self-Force
  Orders}}, \href{https://doi.org/10.1103/215k-27sj}{\emph{Phys. Rev. Lett.}
  {\bfseries 135} (2025) 251401}
  [\href{https://arxiv.org/abs/2506.20665}{{\ttfamily 2506.20665}}].

\bibitem{BernEtAl:2025G5}
Z.~Bern, E.~Herrmann, R.~Roiban, M.~S. Ruf, A.~V. Smirnov, S.~Smith et~al.,
  \emph{{Scattering Amplitudes and Conservative Binary Dynamics at
  $\mathcal{O}(G^5)$ without Self-Force Truncation}},
  \href{https://doi.org/10.1103/zjcp-ssrw}{\emph{Phys. Rev. Lett.} {\bfseries
  137} (2026) 021402} [\href{https://arxiv.org/abs/2512.23654}{{\ttfamily
  2512.23654}}].

\bibitem{DriesseEtAl:2026PM5}
M.~Driesse, G.~U. Jakobsen, G.~Mogull, C.~Nega, J.~Plefka, B.~Sauer et~al.,
  \emph{{Conservative Black Hole Scattering at Fifth Post-Minkowskian and
  Second Self-Force Order}},
  \href{https://doi.org/10.1103/4dvk-nglx}{\emph{Phys. Rev. Lett.} {\bfseries
  137} (2026) 081402} [\href{https://arxiv.org/abs/2601.16256}{{\ttfamily
  2601.16256}}].

\bibitem{BernEtAl:2026complete}
Z.~Bern, R.~Roiban, M.~S. Ruf, M.~Sergola, S.~Smith, M.~Wilhelm et~al.,
  \emph{{Binary Black Hole Dynamics at Fifth Order in Newton's Constant}},
  \href{https://arxiv.org/abs/2612.21281}{{\ttfamily 2612.21281}}.

\bibitem{Foffa:2016rgu}
S.~Foffa, P.~Mastrolia, R.~Sturani and C.~Sturm, \emph{{Effective field theory
  approach to the gravitational two-body dynamics, at fourth post-Newtonian
  order and quintic in the Newton constant}},
  \href{https://doi.org/10.1103/PhysRevD.95.104009}{\emph{Phys. Rev. D}
  {\bfseries 95} (2017) 104009}
  [\href{https://arxiv.org/abs/1612.00482}{{\ttfamily 1612.00482}}].

\bibitem{DamourJaranowski:2017}
T.~Damour and P.~Jaranowski, \emph{{Four-loop static contribution to the
  gravitational interaction potential of two point masses}},
  \href{https://doi.org/10.1103/PhysRevD.95.084005}{\emph{Phys. Rev. D}
  {\bfseries 95} (2017) 084005}
  [\href{https://arxiv.org/abs/1701.02645}{{\ttfamily 1701.02645}}].

\bibitem{Foffa:2019hrb}
S.~Foffa, P.~Mastrolia, R.~Sturani, C.~Sturm and W.~J. Torres~Bobadilla,
  \emph{{Static two-body potential at fifth post-Newtonian order}},
  \href{https://doi.org/10.1103/PhysRevLett.122.241605}{\emph{Phys. Rev. Lett.}
  {\bfseries 122} (2019) 241605}
  [\href{https://arxiv.org/abs/1902.10571}{{\ttfamily 1902.10571}}].

\bibitem{Blumlein:2019zku}
J.~Bl{\"u}mlein, A.~Maier and P.~Marquard, \emph{{Five-Loop Static Contribution
  to the Gravitational Interaction Potential of Two Point Masses}},
  \href{https://doi.org/10.1016/j.physletb.2019.135100}{\emph{Phys. Lett. B}
  {\bfseries 800} (2020) 135100}
  [\href{https://arxiv.org/abs/1902.11180}{{\ttfamily 1902.11180}}].

\bibitem{Brunello:2025gpf}
G.~Brunello, M.~K. Mandal, P.~Mastrolia, R.~Patil, M.~Pegorin, J.~Ronca et~al.,
  \emph{{Six-Loop Gravitational Interactions at the Sixth Post-Newtonian
  Order}}, \href{https://doi.org/10.1103/c2r3-cqtf}{\emph{Phys. Rev. Lett.}
  {\bfseries 137} (2026) 111401}
  [\href{https://arxiv.org/abs/2512.19498}{{\ttfamily 2512.19498}}].

\bibitem{Brunello:2026anu}
G.~Brunello, M.~K. Mandal, P.~Mastrolia, R.~Patil, M.~Pegorin, S.~Smith et~al.,
  \emph{{All-Order Structure of Static Gravitational Interactions and the
  Seventh Post-Newtonian Potential}},
  \href{https://doi.org/10.1103/kcxq-7zsk}{\emph{Phys. Rev. Lett.} {\bfseries
  137} (2026) 201401} [\href{https://arxiv.org/abs/2604.14134}{{\ttfamily
  2604.14134}}].

\bibitem{LiuYuan:2026}
Z.~Liu and X.-B. Yuan, \emph{{Gravity between two masses beyond Newton's law}},
   \href{https://arxiv.org/abs/2610.40462}{{\ttfamily 2610.40462}}.

\bibitem{LiuZhang:2026}
Z.~Liu and Y.~Zhang, \emph{{Exact static potential at second self-force order
  in general relativity: Elliptic structure and gauge collapse}},
  \href{https://arxiv.org/abs/2612.37374}{{\ttfamily 2612.37374}}.

\bibitem{LiuZhang:2026long}
Z.~Liu and Y.~Zhang, \emph{{Gauge structure and analytic properties of the
  static potential at second self-force order}},
  \href{https://doi.org/10.5281/zenodo.25736055}{\emph{Zenodo} (2026)
  25736055}.

\bibitem{LiuMaWangZhang:2026}
J.~Liu, X.~Ma, X.-P. Wang and J.-J. Zhang, \emph{{Two-body gravity from
  self-consistent matching of nonlinear fields}},
  \href{https://arxiv.org/abs/2612.41258}{{\ttfamily 2612.41258}}.

\bibitem{Monteiro:2026}
R.~Monteiro, \emph{{Exact static two-body gravitational potential at first
  self-force order}},  \href{https://arxiv.org/abs/2611.03511}{{\ttfamily
  2611.03511}}.

\bibitem{Monteiro:2026second}
R.~Monteiro, \emph{{Exact static two-body gravitational potential at second
  self-force order}},  \href{https://arxiv.org/abs/2612.38792}{{\ttfamily
  2612.38792}}.

\bibitem{Mirshekari:2013vb}
S.~Mirshekari and C.~M. Will, \emph{{Compact binary systems in scalar-tensor
  gravity: Equations of motion to 2.5 post-Newtonian order}},
  \href{https://doi.org/10.1103/PhysRevD.87.084070}{\emph{Phys. Rev. D}
  {\bfseries 87} (2013) 084070}
  [\href{https://arxiv.org/abs/1301.4680}{{\ttfamily 1301.4680}}].

\bibitem{Bernard:2018hta}
L.~Bernard, \emph{{Dynamics of compact binary systems in scalar-tensor
  theories: Equations of motion to the third post-Newtonian order}},
  \href{https://doi.org/10.1103/PhysRevD.98.044004}{\emph{Phys. Rev. D}
  {\bfseries 98} (2018) 044004}
  [\href{https://arxiv.org/abs/1802.10201}{{\ttfamily 1802.10201}}].

\bibitem{Kuntz:2019zef}
A.~Kuntz, F.~Piazza and F.~Vernizzi, \emph{{Effective field theory for
  gravitational radiation in scalar-tensor gravity}},
  \href{https://doi.org/10.1088/1475-7516/2019/05/052}{\emph{JCAP} {\bfseries
  05} (2019) 052} [\href{https://arxiv.org/abs/1902.04941}{{\ttfamily
  1902.04941}}].

\bibitem{Almeida:2024uph}
G.~L. Almeida, \emph{{Binary dynamics to second post-Newtonian order in
  scalar-tensor and Einstein-scalar-Gauss-Bonnet gravity from effective field
  theory}}, \href{https://doi.org/10.1103/PhysRevD.109.084060}{\emph{Phys. Rev.
  D} {\bfseries 109} (2024) 084060}
  [\href{https://arxiv.org/abs/2402.13996}{{\ttfamily 2402.13996}}].

\bibitem{Wilson-Gerow:2025xhr}
J.~Wilson-Gerow, \emph{{Conservative dynamics of relativistic binaries beyond
  Einstein gravity}}, \href{https://doi.org/10.1103/99k7-whlt}{\emph{Phys. Rev.
  D} {\bfseries 112} (2025) 044004}
  [\href{https://arxiv.org/abs/2503.02867}{{\ttfamily 2503.02867}}].

\bibitem{Bernard:2026old}
L.~Bernard, T.~Jain and S.~Mougiakakos, \emph{{Scattering angle at 3PM in
  scalar-tensor theories using the PM-EFT formalism}},
  \href{https://doi.org/10.1007/JHEP06(2026)252}{\emph{JHEP} {\bfseries 06}
  (2026) 252} [\href{https://arxiv.org/abs/2601.17503}{{\ttfamily
  2601.17503}}].

\bibitem{Almeida:2026abr}
G.~L. Almeida, Y.~Du, Z.~Liu and H.~Wang, \emph{{Conservative binary dynamics
  to third post-Minkowskian order beyond general relativity}},
  \href{https://doi.org/10.1103/sc1g-hj7w}{\emph{Phys. Rev. Lett.} {\bfseries
  137} (2026) 221602} [\href{https://arxiv.org/abs/2602.08876}{{\ttfamily
  2602.08876}}].

\bibitem{Almeida:2026stat}
G.~L. Almeida, Z.~Liu and J.~Zhang, \emph{{Five-loop static two-body potential
  in massless scalar-tensor gravity}},
  \href{https://arxiv.org/abs/2610.30972}{{\ttfamily 2610.30972}}.

\bibitem{Buchdahl:1959}
H.~A. Buchdahl, \emph{{Reciprocal static metrics and scalar fields in the
  general theory of relativity}},
  \href{https://doi.org/10.1103/PhysRev.115.1325}{\emph{Phys. Rev.} {\bfseries
  115} (1959) 1325}.

\bibitem{KolSmolkin:2008}
B.~Kol and M.~Smolkin, \emph{{Non-Relativistic Gravitation: From Newton to
  Einstein and Back}},
  \href{https://doi.org/10.1088/0264-9381/25/14/145011}{\emph{Class. Quant.
  Grav.} {\bfseries 25} (2008) 145011}
  [\href{https://arxiv.org/abs/0712.4116}{{\ttfamily 0712.4116}}].

\bibitem{Kol:2010si}
B.~Kol and M.~Smolkin, \emph{{Einstein's action and the harmonic gauge in terms
  of Newtonian fields}},
  \href{https://doi.org/10.1103/PhysRevD.85.044029}{\emph{Phys. Rev. D}
  {\bfseries 85} (2012) 044029}
  [\href{https://arxiv.org/abs/1009.1876}{{\ttfamily 1009.1876}}].

\bibitem{Barrientos:2024uuq}
J.~Barrientos, A.~Cisterna, M.~Hassaine and J.~Oliva, \emph{{Revisiting
  Buchdahl transformations: new static and rotating black holes in vacuum,
  double copy, and hairy extensions}},
  \href{https://doi.org/10.1140/epjc/s10052-024-13383-4}{\emph{Eur. Phys. J. C}
  {\bfseries 84} (2024) 1011}
  [\href{https://arxiv.org/abs/2404.12194}{{\ttfamily 2404.12194}}].

\bibitem{Ehlers:1959aug}
J.~Ehlers, \emph{{Transformations of static exterior solutions of Einstein's
  gravitational field equations into different solutions by means of conformal
  mapping}}, {\emph{Colloq. Int. CNRS} {\bfseries 91} (1962) 275}.

\bibitem{Geroch:1970nt}
R.~P. Geroch, \emph{{A method for generating solutions of Einstein's
  equations}}, \href{https://doi.org/10.1063/1.1665681}{\emph{J. Math. Phys.}
  {\bfseries 12} (1971) 918}.

\bibitem{Stephani:2003tm}
H.~Stephani, D.~Kramer, M.~A.~H. MacCallum, C.~Hoenselaers and E.~Herlt,
  \emph{{Exact solutions of Einstein's field equations}}, Cambridge Monographs
  on Mathematical Physics. Cambridge University Press, 2nd~ed., 2003,
  \href{https://doi.org/10.1017/CBO9780511535185}{10.1017/CBO9780511535185}.

\bibitem{Sennett:2017lcx}
N.~Sennett, L.~Shao and J.~Steinhoff, \emph{{Effective action model of
  dynamically scalarizing binary neutron stars}},
  \href{https://doi.org/10.1103/PhysRevD.96.084019}{\emph{Phys. Rev. D}
  {\bfseries 96} (2017) 084019}
  [\href{https://arxiv.org/abs/1708.08285}{{\ttfamily 1708.08285}}].

\bibitem{Majumdar:1947eu}
S.~D. Majumdar, \emph{{A class of exact solutions of Einstein's field
  equations}}, \href{https://doi.org/10.1103/PhysRev.72.390}{\emph{Phys. Rev.}
  {\bfseries 72} (1947) 390}.

\bibitem{Papaetrou:1947ib}
A.~Papapetrou, \emph{{A static solution of the equations of the gravitational
  field for an arbitrary charge distribution}}, {\emph{Proc. Roy. Irish Acad.
  A} {\bfseries 51} (1947) 191}.

\bibitem{Fisher:1948yn}
I.~Z. Fisher, \emph{{Scalar mesostatic field with regard for gravitational
  effects}}, {\emph{Zh. Eksp. Teor. Fiz.} {\bfseries 18} (1948) 636}
  [\href{https://arxiv.org/abs/gr-qc/9911008}{{\ttfamily gr-qc/9911008}}].

\bibitem{Janis:1968zz}
A.~I. Janis, E.~T. Newman and J.~Winicour, \emph{{Reality of the Schwarzschild
  Singularity}}, \href{https://doi.org/10.1103/PhysRevLett.20.878}{\emph{Phys.
  Rev. Lett.} {\bfseries 20} (1968) 878}.

\bibitem{Buonanno:1998gg}
A.~Buonanno and T.~Damour, \emph{{Effective one-body approach to general
  relativistic two-body dynamics}},
  \href{https://doi.org/10.1103/PhysRevD.59.084006}{\emph{Phys. Rev. D}
  {\bfseries 59} (1999) 084006}
  [\href{https://arxiv.org/abs/gr-qc/9811091}{{\ttfamily gr-qc/9811091}}].

\bibitem{Julie:2017pkb}
F.-L. Juli{\'e} and N.~Deruelle, \emph{{Two-body problem in Scalar-Tensor
  theories as a deformation of General Relativity: an Effective-One-Body
  approach}}, \href{https://doi.org/10.1103/PhysRevD.95.124054}{\emph{Phys.
  Rev. D} {\bfseries 95} (2017) 124054}
  [\href{https://arxiv.org/abs/1703.05360}{{\ttfamily 1703.05360}}].

\bibitem{Julie:2017ucp}
F.-L. Juli{\'e}, \emph{{Reducing the two-body problem in scalar-tensor theories
  to the motion of a test particle: a scalar-tensor effective-one-body
  approach}}, \href{https://doi.org/10.1103/PhysRevD.97.024047}{\emph{Phys.
  Rev. D} {\bfseries 97} (2018) 024047}
  [\href{https://arxiv.org/abs/1709.09742}{{\ttfamily 1709.09742}}].

\bibitem{Julie:2022qux}
F.-L. Juli{\'e}, V.~Baibhav, E.~Berti and A.~Buonanno, \emph{{Third
  post-Newtonian effective-one-body Hamiltonian in scalar-tensor and
  Einstein-scalar-Gauss-Bonnet gravity}},
  \href{https://doi.org/10.1103/PhysRevD.107.104044}{\emph{Phys. Rev. D}
  {\bfseries 107} (2023) 104044}
  [\href{https://arxiv.org/abs/2212.13802}{{\ttfamily 2212.13802}}].

\bibitem{Jain:2022nxs}
T.~Jain, P.~Rettegno, M.~Agathos, A.~Nagar and L.~Turco,
  \emph{{Effective-one-body Hamiltonian in scalar-tensor gravity at third
  post-Newtonian order}},
  \href{https://doi.org/10.1103/PhysRevD.107.084017}{\emph{Phys. Rev. D}
  {\bfseries 107} (2023) 084017}
  [\href{https://arxiv.org/abs/2211.15580}{{\ttfamily 2211.15580}}].

\bibitem{Jain:2023fvt}
T.~Jain, \emph{{Nonlocal-in-time effective one body Hamiltonian in
  scalar-tensor gravity at third post-Newtonian order}},
  \href{https://doi.org/10.1103/PhysRevD.107.084018}{\emph{Phys. Rev. D}
  {\bfseries 107} (2023) 084018}
  [\href{https://arxiv.org/abs/2301.01070}{{\ttfamily 2301.01070}}].

\bibitem{Jain:2023vlf}
T.~Jain, \emph{{Gravitational scattering up to third post-Newtonian
  approximation for conservative dynamics: Scalar-tensor theories}},
  \href{https://doi.org/10.1103/PhysRevD.108.104071}{\emph{Phys. Rev. D}
  {\bfseries 108} (2023) 104071}
  [\href{https://arxiv.org/abs/2304.09052}{{\ttfamily 2304.09052}}].

\bibitem{Lang:2013fna}
R.~N. Lang, \emph{{Compact binary systems in scalar-tensor gravity. II. Tensor
  gravitational waves to second post-Newtonian order}},
  \href{https://doi.org/10.1103/PhysRevD.89.084014}{\emph{Phys. Rev. D}
  {\bfseries 89} (2014) 084014}
  [\href{https://arxiv.org/abs/1310.3320}{{\ttfamily 1310.3320}}].

\bibitem{Lang:2014osa}
R.~N. Lang, \emph{{Compact binary systems in scalar-tensor gravity. III. Scalar
  waves and energy flux}},
  \href{https://doi.org/10.1103/PhysRevD.91.084027}{\emph{Phys. Rev. D}
  {\bfseries 91} (2015) 084027}
  [\href{https://arxiv.org/abs/1411.3073}{{\ttfamily 1411.3073}}].

\bibitem{Almeida:2026rad}
G.~L. Almeida and M.~R. Khan, \emph{{Radiative dynamics of compact binaries in
  massless scalar-tensor theories via effective field theory methods}},
  \href{https://arxiv.org/abs/2611.41842}{{\ttfamily 2611.41842}}.

\bibitem{Bernard:2019yfz}
L.~Bernard, \emph{{Dipolar tidal effects in scalar-tensor theories}},
  \href{https://doi.org/10.1103/PhysRevD.101.021501}{\emph{Phys. Rev. D}
  {\bfseries 101} (2020) 021501}
  [\href{https://arxiv.org/abs/1906.10735}{{\ttfamily 1906.10735}}].

\bibitem{Bernard:2019yfzE}
L.~Bernard, \emph{{Erratum: Dipolar tidal effects in scalar-tensor theories
  [Phys. Rev. D 101, 021501(R) (2020)]}},
  \href{https://doi.org/10.1103/PhysRevD.107.069901}{\emph{Phys. Rev. D}
  {\bfseries 107} (2023) 069901}.

\bibitem{BernardDonesMougiakakos:2024}
L.~Bernard, E.~Dones and S.~Mougiakakos, \emph{{Tidal effects up to
  next-to-next-to-leading post-Newtonian order in massless scalar-tensor
  theories}}, \href{https://doi.org/10.1103/PhysRevD.109.044006}{\emph{Phys.
  Rev. D} {\bfseries 109} (2024) 044006}
  [\href{https://arxiv.org/abs/2310.19679}{{\ttfamily 2310.19679}}].

\bibitem{Creci:2024wfu}
G.~Creci, I.~van Gemeren, T.~Hinderer and J.~Steinhoff, \emph{{Tidal effects in
  gravitational waves from neutron stars in scalar-tensor theories of
  gravity}},
  \href{https://doi.org/10.21468/SciPostPhysCore.8.2.042}{\emph{SciPost Phys.
  Core} {\bfseries 8} (2025) 042}
  [\href{https://arxiv.org/abs/2412.06620}{{\ttfamily 2412.06620}}].

\bibitem{Liu:2026tidal}
Z.~Liu and H.~Wang, \emph{{Conservative tidal effects to third post-Minkowskian
  order in scalar-tensor theories}},
  \href{https://arxiv.org/abs/2611.30762}{{\ttfamily 2611.30762}}.

\bibitem{Fock:1959}
V.~A. Fock, \emph{{The Theory of Space, Time and Gravitation}}. Pergamon Press,
  London, 1959.

\bibitem{tHooftVeltman:1972}
G.~'t~Hooft and M.~Veltman, \emph{{Regularization and renormalization of gauge
  fields}}, \href{https://doi.org/10.1016/0550-3213(72)90279-9}{\emph{Nucl.
  Phys. B} {\bfseries 44} (1972) 189}.

\bibitem{Hadamard:1923}
J.~Hadamard, \emph{{Lectures on Cauchy's Problem in Linear Partial Differential
  Equations}}. Yale University Press, New Haven, 1923.

\bibitem{DamourJaranowskiSchafer:2001}
T.~Damour, P.~Jaranowski and G.~Sch{\"a}fer, \emph{{Dimensional regularization
  of the gravitational interaction of point masses}},
  \href{https://doi.org/10.1016/S0370-2693(01)00642-6}{\emph{Phys. Lett. B}
  {\bfseries 513} (2001) 147}
  [\href{https://arxiv.org/abs/gr-qc/0105038}{{\ttfamily gr-qc/0105038}}].

\bibitem{BlanchetDamourEspositoFarese:2004}
L.~Blanchet, T.~Damour and G.~Esposito-Far{\`e}se, \emph{{Dimensional
  regularization of the third post-Newtonian dynamics of point particles in
  harmonic coordinates}},
  \href{https://doi.org/10.1103/PhysRevD.69.124007}{\emph{Phys. Rev. D}
  {\bfseries 69} (2004) 124007}
  [\href{https://arxiv.org/abs/gr-qc/0311052}{{\ttfamily gr-qc/0311052}}].

\bibitem{Lenstra:1982eee}
A.~K. Lenstra, H.~W. Lenstra, Jr. and L.~Lov{\'a}sz, \emph{{Factoring
  polynomials with rational coefficients}},
  \href{https://doi.org/10.1007/BF01457454}{\emph{Math. Ann.} {\bfseries 261}
  (1982) 515}.

\bibitem{FLINT}
{The FLINT team}, ``{FLINT: Fast Library for Number Theory}.'' Version 3,
  \url{https://flintlib.org}, 2025.

\bibitem{Vermaseren:2000FORM}
J.~A.~M. Vermaseren, \emph{{New features of FORM}},
  \href{https://arxiv.org/abs/math-ph/0010025}{{\ttfamily math-ph/0010025}}.

\end{thebibliography}
\end{document}